# Mass-Invariant Transformation of Pinned Divacancy-Interstitial Clusters into Hexagonal {113} Phase in ion implanted and Electron irradiated Si: In situ HRTEM, GPA Study and DFT calculations

*L. Fedina[1], A. Gutakovskii[1], N. Zakharov[2], N. Sobolev[3]*

*Dedicated to Academician A.L. Aseev on the occasion of his 80th birthday*

[1] Rzhanov Institute of Semiconductor Physics, Lavrentiev Av. 13, Novosibirsk 630090, Russia; [2]Max Planck Institute of Microstructure Physics, Halle 06120, Germany; [3]Ioffe Physico-Technical Institute 194021 St. Petersburg, Russia

fedina@ isp.nsc.ru

## Abstract

The structural evolution of radiation-induced defects in Si —progressing from the initial Watkins divacancy configuration pinned by two self-interstitials ($V_2$-2I) to a new stable hexagonal $H\text{-}Si_{113}$ model—is investigated using in situ high-resolution transmission electron microscopy (HRTEM) irradiation experiments coupled with extensive HRTEM investigations and image simulations, geometric phase analysis (GPA), and modified density functional theory (DFT) calculations. We demonstrate that regardless of the implanted ion mass ($Er^+$ vs. $O^+$) or irradiation source (400 keV and 1250 keV electrons), the structural transformation follows a universally identical pathway. The dynamic HRTEM contrast evolution from the pristine V2-I-{113} state to the final $H\text{-}Si_{113}$ structure is consistently described by a distinctive rhombus composed of four high-brightness spots. Notably, two lateral side spots lying along the horizontal axis within this configuration always exhibit enhanced brightness—directly signifying the formation of the Watkins divacancy core. The presence of oxygen decorating the dangling bonds cannot be excluded, as it further amplifies the intensity of these horizontal lateral spots. Strikingly, these bright spots correspond precisely to the atomic chains of the silicon lattice accumulating divacancies, with a localized crystallographic shear ~1.5 Å along $<332>$ serving as the sole distinguishing factor between the evolving structures. This invariance and high thermal stability up to 700 °C are rooted in a localized reconstruction mechanism confined entirely within the second coordination sphere of the defect core, where two split interstitials systematically shift from their native lattice sites directly into a divacancy configuration to form a pair four-fold coordination defects (FFCDs) accommodating stable di-interstitials, and finally new $H\text{-}Si_{113}$ phase.

## Introduction

A central challenge in the radiation physics of semiconductors has been reconciling the high thermal stability of pinned point-defect aggregates with theoretical predictions of rapid mutual annihilation [1-7]. According to the seminal insights of G. D. Watkins [8-10], high-energy electron irradiation generates highly mobile Frenkel pairs, wherein silicon self-interstitials can become structurally trapped in close proximity to a divacancy ($V_2$), dynamically suppressing its reorientation and modifying its electronic state. While conventional density functional theory (DFT) calculations frequently predict the immediate recombination of such closely spaced vacancy-interstitial complexes [6], our quantitative strain mapping via Geometric Phase Analysis (GPA) of HRTEM image reveals a near-perfect elastic strain compensation. The compressive strain fields produced by a pair of $<110>$-split self-interstitials ($\varepsilon_{yy}$= -4% and -3%) effectively counteract the tensile strain ($\varepsilon_{yy}$ = +6.5%) induced by the inward relaxation of the $V_2$ cavity, thereby locking the complex into a deep metastable potential well that survives at temperatures as high as 700 °C.

Crucially, our systematic comparison between heavy $Er^+$ ion implantation, fast electron irradiation, and light $O^+$ ion implantation demonstrates that the kinetic evolution of these complexes is fundamentally independent of the projectile mass. In all scenarios, the structural transition yields remarkably identical atomic configurations. The initial clustering stages manifest as a specific "R-structure" (Rstr) contrast, visible under HRTEM as a prominent rhombus of four high-brightness spots aligned with the nodes of a perfect diamond lattice. Within this rhombus, the two lateral side spots lying along the horizontal axis always maintain enhanced intensity, which acts as a direct crystallographic signature of the baseline Watkins divacancy complex. Furthermore, the presence of interstitial oxygen (Oi) capturing the dangling bonds of the vacancy core further increases the brightness of these horizontal nodes. The structural transition from this symmetric Rstr cluster into the final, macroscopically sheared hexagonal $H\text{-}Si_{113}$ phase proceeds via the glide of a partial Shockley dislocation ($\sim a/16<332>$). Because the entire atomic rearrangement is strictly confined within the second coordination sphere—governed by the sequential shift of split-interstitials into a vacancy domain with a modified configuration—the underlying lattice backbone remains undisturbed.

The atomistic mechanism underlying the structural evolution of the $V_2\text{-}2I$ clusters directly resolves a long-standing historical hypothesis in semiconductor radiation physics. The foundational concept that a radiation-induced divacancy in silicon can be perturbed and locked against reorientation by the strain field of a nearby trapped defect was originally proposed by G. D. Watkins in the late 1960s [9,10] and promptly invoked to interpret rapid annealing kinetics [11]. Subsequently, in their seminal 1984 study, Harris and Watkins systematically formalized the model of this "nonreorientable" divacancy [12]. Based on low-temperature electron paramagnetic resonance (EPR) anomalies, they deduced that a large fraction of radiation-induced divacancies was configurationally frozen by nearby trapped self-interstitials. Remarkably, they predicted that upon minor thermal activation, these closely correlated complexes would undergo a localized structural collapse, —a direct "pop-back" rearrangement of the interstitials into the divacancy core.

While Harris and Watkins could only infer this phenomenon indirectly through spectral symmetries, our in situ HRTEM irradiation experiments and extensive HRTEM investigations provide the first direct, real-space visualization of this atomic-scale transition. The physical constraints of our high-resolution imagery dictate that the transformation from the symmetric R-structure into the extended hexagonal $H\text{-}Si_{113}$ phase proceeds precisely via this short-range migration channel. Rather than triggering complete defect annihilation, the cooperative reorganization of the $V_2\text{-}2I$ complex into paired four-fold coordinated defects (FFCDs) that accommodate stable di-interstitials drives a localized bond-switching sequence, which is subsequently locked in by a domain-localized fractional Shockley shear of $a/16<332>$. Our empirical structural data thus provide a spectacular real-space validation of Watkins’ historical foresight, demonstrating that the entire macroscopic transformation remains rigorously confined within the second coordination sphere of the original defect core.

The paradigm of immediate, athermal recombination of closely spaced Frenkel pairs has long dominated semiconductor radiation physics, frequently overshadowing alternative kinetic pathways [1,2]. However, the conceptual framework of cooperative vacancy–interstitial clusterization on {113} planes was pioneered by one of the present authors as early as 1995, suggesting that specific structural constraints can stabilize intimately correlated point defects [13]. This baseline model was subsequently expanded into a comprehensive dynamic framework in an invited volume, which evaluated intrinsic point-defect clustering kinetics as a function of surface passivation, dopant type and concentration, electron flux, and temperature under high-voltage electron microscopy (HVEM) and HRTEM irradiation [14]. A few years later (in 2000), it was demonstrated that the high probability of vacancy agglomeration within {113} planes—in the form of weakly relaxed, chain-like defects—served as the primary driving force for the subsequent clustering of self-interstitials within the same crystallographic planes [15]. Soon after, building upon our concept of weakly relaxed vacancy-chain formation on {113} planes, a crucial theoretical framework was introduced by J. P. Goss, R. Jones, and co-workers [16]. Their model demonstrated that continuous vacancy chains could indeed be stabilized against collapse by means of a minor initial shift within the {113} plane along the $<332>$ direction—with a magnitude of ~0.5 Å.

However, despite their high information density, extensive early macro-kinetic and atomic-scale observations of interstitial–vacancy pair clustering [4] initially appeared primarily in specialized volumes and conference proceedings, awaiting rigorous *ab initio* verification. In our current investigation, by combining extensive DFT calculations with advanced HRTEM techniques, we finally demonstrate the complete structural evolution of Watkins divacancies ordered within {113} planes—pinned by two self-interstitials ($V_2$-2I)—into a stable hexagonal $H\text{-}Si_{113}$ phase exhibiting a clathrate-like topology.

## 2. Experimental and Theoretical Methodology

### 2.1. Experimental High-Resolution Electron Microscopy

High-resolution transmission electron microscopy (HRTEM)—utilizing a suite of complementary instruments—was employed to conduct *in situ* electron-irradiation experiments, allowing for the real-time observation of the formation of {113}-type defects. Furthermore, these defects were analyzed following high-temperature (600 °C) erbium implantation, as well as after oxygen-ion implantation followed by annealing at 700 °C. Microstructural characterization was performed on a JEM-4000EX microscope with a point-to-point resolution of 1.6 Å, a high-voltage JEM-ARM1300S instrument offering a resolution of 1.2 Å equipped with an *in situ* heating holder for thermal treatments up to 1000 °C, and an aberration-corrected FEI Titan 80-300 microscope providing a sub-angstrom resolution of 0.8 Å. To quantify local atomic displacements, lattice distortions, and regional strain fields surrounding the structural defects, Geometric Phase Analysis (GPA) was systematically applied to the obtained experimental micrographs.

### 2.2. Structural Modeling and HRTEM Contrast Simulation

Initial structural configurations and geometric optimizations of the Si lattice in the (110) cross-section—containing Watkins divacancy defects (LP-$V_2$ model [17]) ordered within the {113} planes along [110] atomic chains at a spacing of 0.768 nm—were executed using the HyperChem 7.0 software within the molecular mechanics ($MM^+$) approximation in a cell measuring 43x42x42 $Å^3$. Within this framework, extended {113} defects—representing ordered $V_2$ cores pinned by one or two [110]-split self-interstitials at second-neighbor sites adjacent to $V_2$—were systematically generated and evaluated with respect to their transformation into four-fold coordinated defects (FFCDs). To validate the proposed atomistic models against experimental data, HRTEM image contrast simulations were performed using the proprietary MUSLI software package developed by Dr. A. Chuvilin [18]. The simulated profiles were directly compared with experimental HRTEM micrographs to determine the most energetically and structurally favorable defect topologies. Notably, the difference in bond lengths for the <110>-split self-interstitials obtained via $MM^{+}$ optimization versus *ab initio* calculations [19] did not exceed 0.2 Å.

## 2.3. First-Principles Density Functional Theory Calculations

First-principles spin-polarized DFT calculations (GGA and LDA) of neutral $V_2$, split- <110> self-interstitial (I), and $V_2$-I complex in crystalline Si were performed using the VASP code with PAW and ultrasoft Vanderbilt pseudopotentials. A 64-atom supercell (a = 5.46Å), a 2x2x2 Monkhorst-Pack k-point mesh, and a 250 eV plane-wave cutoff energy were employed, with structural relaxations converged to residual forces below 0.01 eV/Å and an electronic energy tolerance of $10^{-4}$ eV.

The final H-$Si_{113}$ defect structure consisting of $V_2$-$I_2$ clusters was calculated within the framework of Density Functional Theory (DFT), as implemented in the SIESTA code. Calculations were carried out utilizing both the LDA and GGA approximations for the exchange-correlation functionals to ensure consistency. The core-valence interactions were treated using norm-conserving pseudopotentials, while the valence electron wave functions were expanded in a linear combination of numerical atomic orbitals (LCAO) basis set (typically of double-zeta polarized, DZP, quality). The Brillouin zone of the 304-atom defect-containing supercell was sampled using a well-converged Monkhorst-Pack 1x6x6 k-point grid. The real-space integration mesh was defined by a strict Mesh Cutoff energy of 200 Ry to guarantee stable total energy convergence. All atomic coordinates were allowed to fully relax until the residual forces acting on each individual atom fell below the target convergence tolerance.

## 3. Results and Discussions

### 3.1. *In Situ* HRTEM Irradiation of $Si_3N_4$-Capped Fz-Si(110) Foils at 400 keV in JEM-4000EX

To directly investigate the initial stages of radiation-induced point-defect clustering away from the dominant interstitial-driven pathways, *in situ* HRTEM irradiation experiments were performed on thin silicon foils encapsulated from both sides with 5-nm protective amorphous $Si_3N_4$ films. In contrast to conventional uncapped electron-irradiation regimes—where the proximity of open surfaces typically promotes an interstitial-type supersaturation that stabilizes the classic Takeda {113} defect structures [20]—the presence of the $Si_3N_4$ capping layers fundamentally alters the boundary conditions of the specimen. The $Si_3N_4$ interface acts as a preferable sink for self-interstitials while concurrently enforcing a localized vacancy supersaturation within the crystalline silicon matrix. Under these vacancy-dominated kinetics, electron irradiation at an energy of 400 keV for 40 s leads to the primary nucleation of pure Watkins divacancy ($V_2$) clusters, as captured in Fig. 1(a) and further supported by HRTEM image simulations [Fig. 1(e)]. For the purpose of comparing HRTEM images of ordered Watkins divacancies along [110] atomic chains, comprehensive thickness-defocus maps of simulated $V_2$-{113} defect images, including sponge-like vacancy chains on {113} planes—in which individual vacancies are separated by two silicon atoms— is presented in the Supplemental Material (Section S1, Fig. S1 (a) and (b)).

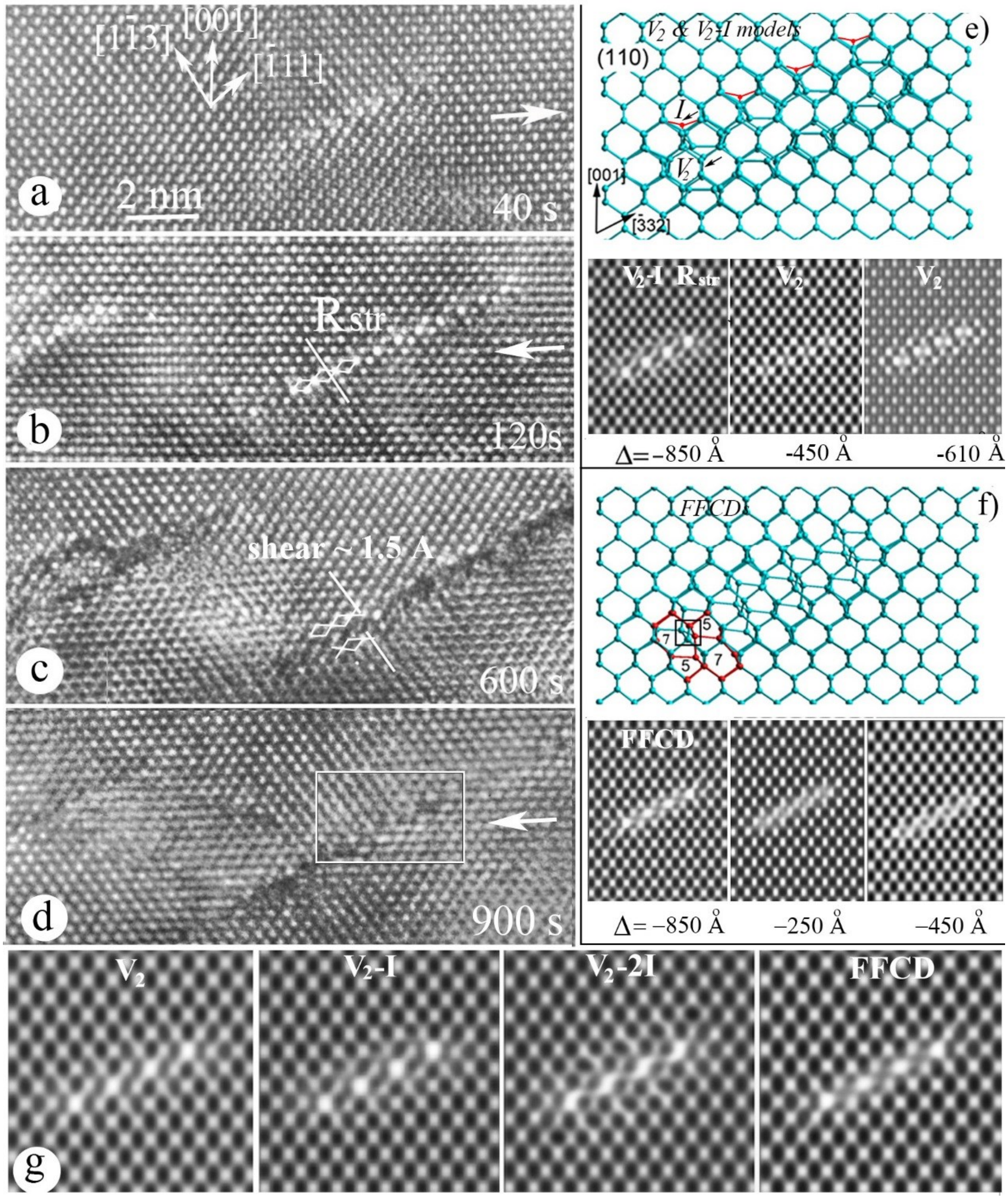

**Figure 1.** *In situ* HRTEM kinetics and atomistic modeling of radiation-induced defect clustering and transformation in the Si lattice. **(a)** Initial stage of irradiation (40 s) demonstrating an accumulation of pure divacancies ($V_2$) along [110] atomic chains located in (1-13) planes. **(b)** Structural evolution after 120 s of irradiation, showing the emergence of the characteristic four-spot rhombus ($R_{str}$) contrast pattern. (**c, d**) Advanced stages of irradiation (600–900 s), leading to the appearance of strain contrast and a local displacement (by approximately 1.5 Å) within the (1-13) defect plane along the [3-32] direction (c), as well as partial defect recombination (d), while the characteristic Rstr contrast is strictly preserved both above and below the displacement plane. **(e, f)** Atomistic simulation layout: HyperChem 7.0 modeling of the atomic structures and corresponding simulated HRTEM images of the (1-13) defects —ranging from the initial ordered divacancies (Watkins LP-$V_2$ model [17]), shown in green with simulated images at defocus values of -450 Å and -610 Å **(e)**, to their single-sided pinning by [110]-split self-interstitials (incorporating red spheres), with simulated contrast at a defocus of -850 Å **(e)**, and subsequent transformation into a system of paired four-fold coordinated defects (FFCDs) resulting from the further interaction of each divacancy with two [110] -split interstitials **(f)**. This relaxed configuration serves as the initial structural template for subsequent density functional theory (DFT) calculations. **(g)** Comparison panel of simulated HRTEM images illustrating the invariant $R_{str}$ contrast motif at a defocus of -850 Å and a specimen thickness of 76 Å for various defect structures ordered within the {113} plane: pure $V_2$, $V_2$-I, $V_2$-2I, and paired FFCDs.

When the irradiation duration is increased to 120 s [Fig. 1(b)], these ordered clusters of point defects transition into a configuration exhibiting inverted contrast (at a defocus of -850 Å), appearing as a rhombus composed of four bright spots $R_{str}$. If the defocus value is maintained near Scherzer conditions (between -450 Å and -610 Å)—a regime supported by HRTEM simulations for an optimal silicon specimen thickness not exceeding 10 nm (see Supplemental Material, Section S1)—the images remain dominated by contrast features arising directly from the divacancy cores. The spontaneous shift in the effective imaging defocus from -610 Å to -850 Å is attributed to radiation-induced buckling of the thin-foil edge, which enhances the contribution of the second coordination sphere to image formation (the wave-optical aspects of this effect are analyzed in the Supplementary Material) and the visualization of interstitial atoms localized there. Notably, in this experimentally observed $R_{str}$ configuration, the intensity of the horizontal lateral spots is noticeably higher than that of the vertical ones—indicating an asymmetric spatial rearrangement of atomic positions strictly confined within the second coordination sphere of the developing defect core.

Prolonged electron irradiation from 600 to 900 s induces profound structural transformations characterized by the emergence of strong strain contrast and a broadening of the {113} defect thickness—accompanied by a localized partial Shockley-type shear within the defect plane and the onset of partial recombination, as shown in Figs. 1(c) and 1(d). The magnitude of this planar displacement, which propagates along the $<332>$ crystallographic direction within the (1-13) defect plane, reaches approximately 1.5 Å. Remarkably, the rhombus contrast pattern remains preserved not only in the lattice region situated directly above this displacement plane, but also appears within the displacement area itself as a second layer [Fig. 1(c)]. The onset of recombination provides definitive kinetic evidence of the dynamic participation of self-interstitial atoms during the advanced stages of divacancy cluster evolution.

To establish the atomistic mechanism underpinning these observations, molecular mechanics modeling using HyperChem 7.0 (within the valence force-field, or MM+, approximation) and subsequent HRTEM contrast calculations were integrated [Figs. 1(e)–1(g)]. The initial ordered defect array in the (1-13) plane was constructed using the Watkins large-pairing divacancy (LP-$V_2$ [17]) model, which yields a calculated contrast consisting of double bright spots in excellent agreement with the early-stage (40 s) experimental image [Fig. 1(a)]. The distance at which divacancies accumulate along [110] atomic chains is determined by the subsequent attachment of interstitial atoms—which are themselves split along the same [110] direction—and amounts to 0.768 nm. The initial stable $V_2$-2I configuration, observed experimentally via HRTEM in $Er^+$-ion-implanted Si, will be analyzed in detail in Section 3.3. In this observed $V_2$-2I structure, both split-interstitial "dumbbells" are aligned along the [110] direction within atomic chains (columns) located in adjacent {111} planes relative to the divacancy, at a second-neighbor distance. This crucial experimental observation regarding the positioning of interstitial atoms in adjacent atomic columns served as the basis for the further development of the Watkins divacancy model—a divacancy pinned by two [110]-split interstitial atoms—for which first-principles calculations were subsequently attempted. It was found that the formation energy of the $V_2$–I complex decreases by 0.5–0.7 eV upon the attachment of the first interstitial atom to the divacancy (see Supplemental Material, Section S4, Table S1). Therefore, we first constructed a model of ordered divacancies anchored on only one side by [110]-split self-interstitials [Fig. 1(e), incorporating red spheres]. Notably, the calculated HRTEM image obtained for this single-sided configuration at a defocus of −850 Å reproduces the experimental $R_{str}$ pattern for the 120 s irradiation stage exceptionally well. Furthermore, as demonstrated in the comparative panel in Fig. 1(g), all configurations along this evolutionary sequence—from pure $V_2$ and $V_2$-I to $V_2$-2I and paired FFCDs—consistently yield the characteristic $R_{str}$ contrast motif at a defocus of −850 Å, directly confirming the structural invariance of the defect core within the second coordination sphere. Despite their strong overall similarity, subtle yet diagnostic differences emerge between the V2-I and paired FFCD configurations, providing a vital key to identifying the specific transformation stages observed experimentally.

For modeling the late stage of irradiation (900 s), we relied on the established mechanism whereby a closely correlated Frenkel pair, under specific kinetic conditions, transforms into a stable four-fold coordinated defect (FFCD) [1,21]. For a divacancy surrounded by two [110]-split self-interstitials, the spatial overlap of adjacent FFCDs creates a specific local geometry [outlined by a black square in Fig. 1(f)] where a stable [22] di-interstitial ($I_2$) dimer can be accommodated directly within the vacant volume of the original $V_2$ core—supplying the structural template required for subsequent first-principles DFT investigations. This structural requirement explains why the {113} defects in the $Si_3N_4$-capped Fz-Si system ultimately undergo partial recombination at 900 s [Fig. 1(d)], despite exhibiting FFCD contrast and the ~1.5 A fractional shear. Because the amorphous $Si_3N_4$ capping layers act as a strong preferential sink for self-interstitials, the crystalline matrix experiences a persistent interstitial deficit. Consequently, the probability of capturing a second self-interstitial per divacancy to form overlapping, paired FFCDs—which are essential to accommodate a stabilizing $I_2$ dimer and lock the defect into the 3D clathrate $H\text{-}Si_{113}$ phase—is substantially lower than under the point-defect quasi-equilibrium established during hot $Er^+$ implantation (Section 3.3) or the interstitial supersaturation in uncapped $Ge_{0.15}Si_{0.85}$/Si heterostructures (Section 3.2). Lacking this $I_2$-stabilized clathrate core, the sheared FFCD configurations remain metastable and gradually annihilate. The thickness-defocus maps of calculated HRTEM images for all types of clusters ($V_2$-I, $V_2$-2I and FFCD) ordered in the {113} plane demonstrating dominant divacancy HRTEM contrast are presented in the Supplemental Material, Section S1, Fig. S1 (c-e).

### 3.2. *In Situ* HRTEM Electron Irradiation of Strained $Ge_{0.15}Si_{0.85}$/Si(001) Heterostructures at 1250 keV in JEM-ARM1300S

To evaluate the structural evolution of Watkins divacancy complexes under altered boundary conditions and exceptionally high displacement rates, *in situ* irradiation experiments were performed at an accelerated energy of 1250 keV and elevated temperatures (200–400 °C) using a high-voltage electron microscope. Unlike the cap-layered Si/$Si_3N_4$ system discussed in Section 3.1, these specimens featured an open, uncapped cross-sectional surface. In fact, following cross-section preparation and exposure to the atmosphere, an open surface rapidly becomes covered with a native oxide layer. Even at few-nanometer thickness (1.5-3 nm), this layer promotes a preferential sink for vacancies at the surface, as their interaction coefficient with the Si/$SiO_x$ interface is approximately two orders of magnitude higher than that for self-interstitials [23]. Under an exceptionally high electron flux of up to $5 \times 10^{20}$ electrons/$cm^2 \times s$, the radiation kinetics are strongly localized within the tensile-strained Si layer. The nucleation of {113} defects is confined to a narrow region located 80 Å away from the $Ge_{0.15}Si_{0.85}$/Si(001) heterointerface. Full images, including the $Ge_{0.15}Si_{0.85}$/Si(001) heterointerface, are presented in the Supplemental Material (Section S2, Fig. S2).

At the initial stage of electron exposure (60 s), HRTEM observations reveal the primary clustering of close Frenkel pairs [Fig. 2(a)], where the atomic layout consists of vacancy chains accompanied by adjacent [110]-split self-interstitial configurations. This stage manifests as a sequence of accumulating single-vacancy chains—exhibiting approximately half the contrast intensity of perfect atomic columns—flanked by slightly elongated, high-contrast [110]-split atomic columns due to a local compressive strain of (~ 4%), as will be demonstrated quantitatively in Section 3.3. One inset in Fig. 2(a) displays a DFT structural model of an isolated [110]-split self-interstitial in the (110) cross-section—illustrating how the split configuration locally elongates the atomic column (0.1-0.05 nm). The second inset in Fig. 2(a) shows the simulated HRTEM image of I-V pairs ordered on the {113} plane. A direct experimental visualization of such a [110]-split interstitial—acquired in aberration-corrected STEM mode on a Titan 80-300 microscope—is presented in Fig. S3 of the Supplemental material.

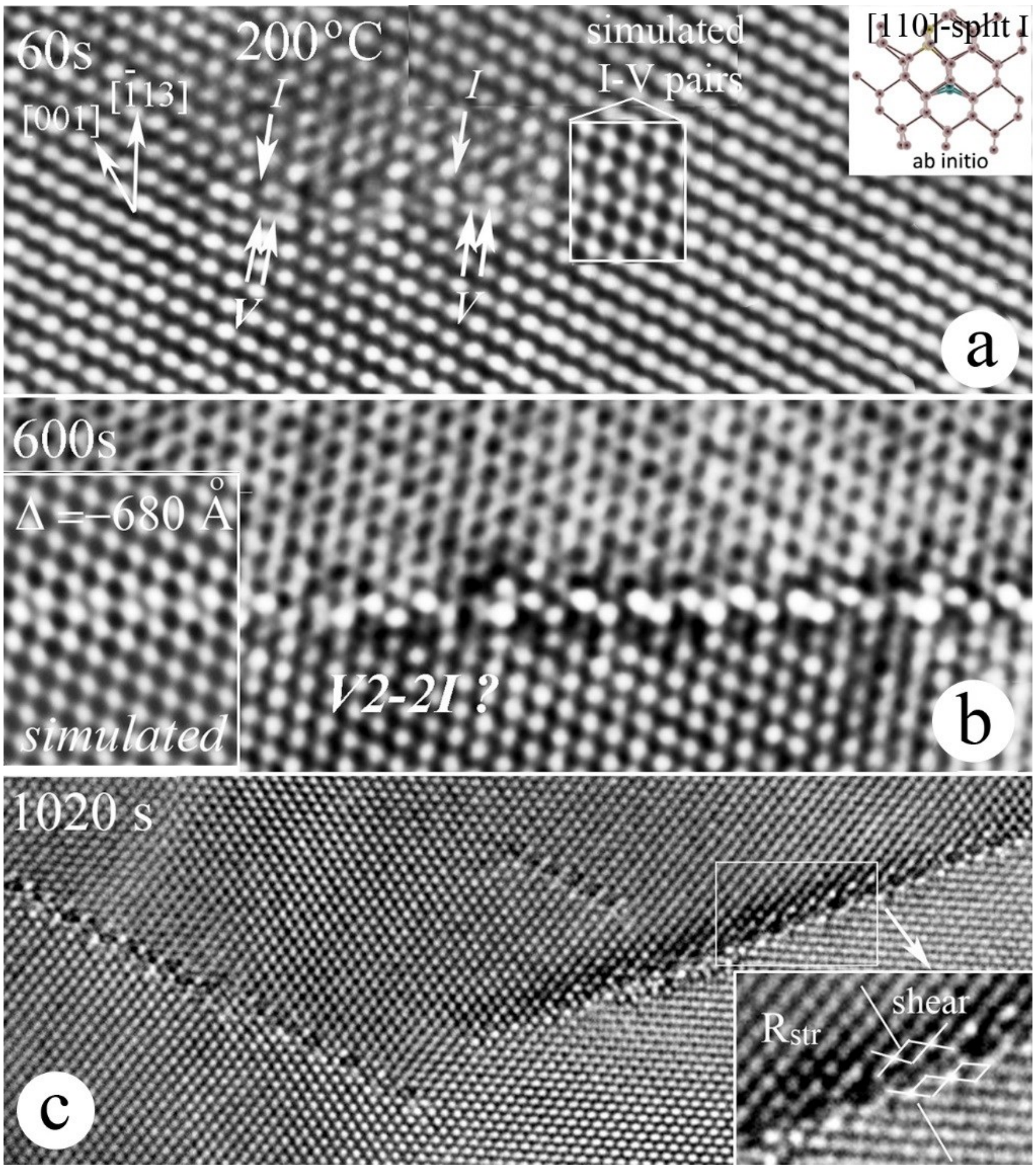

**Figure 2.** *In situ* HRTEM kinetics of {113} defect evolution in the uncapped tensile-strained Si layer under high-intensity 1250 keV electron irradiation at 200 °C in JEM ARM1300S. **(a)** Enlarged view of the initial stage (60 s) of defect formation, revealing half the contrast intensity of perfect atomic columns (shown by double arrows) adjoined by slightly elongated and highly contrasting atomic columns (shown by a single arrow). Two insets show a DFT structural model of the [110]-split self-interstitial atom in the (110) cross-section and simulated HRTEM image of I-V pairs (defocus (-) 360 A and thickness 96 Å) ordered on (-113) plane. **(b)** Structural transition after 600 s, showing the same defect accumulating vacancies and transforming into stable $V_2$-Is complexes with highly pronounced divacancy core contrast. The inset highlights the calculated HRTEM image of a pure $V_2$- (-113) defect modeled at 1250 keV with a defocus of -680 Å and thickness of 96 Å, showing excellent agreement with the experimental contrast. **(c)** Overview image after 1020 s of continuous irradiation, highlighting the formation of broad {113} defects characterized by distinct Rstr contrast motifs with shear along the defect plane.

As the irradiation exposure increases to 600 s [Fig. 2(b)], the localized defect structure undergoes a distinct kinetic transition. Despite the overall interstitial-type supersaturation typically promoted by open specimen surfaces, the high primary displacement rate drives the continuous accumulation of single vacancies into the pre-existing clusters. This process results in the formation of stabilized $V_2$-Is configurations, which exhibit a highly pronounced and sharp contrast corresponding to the developed Watkins divacancy cores—confirmed by the simulated HRTEM image inserted in Fig. 2(b).

Crucially, the structural stabilization of these intermediate $V_2$-Is arrays is explicitly governed by the local tensile strain present near the pseudomorphic $Ge_{0.15}Si_{0.85}$/Si(001) interface, which acts as an energetic barrier preventing point-defect recombination during 1250 keV electron irradiation—in stark contrast to the recombination behavior observed under 400 keV irradiation in Section 3.1. Upon extended irradiation up to 1020 s [Fig. 2(c)], the vacancy-trapping arrays advance into wide (1-13) defects characterized by a double Rstr motif accompanied by a fractional planar shear along the (-111) planes, doubling the total defect thickness to approximately 1.5 nm. Beyond the energetic barrier imposed by the interfacial tensile strain, the high stability of these extended {113} defects at 1020 s—in sharp contrast to their annihilation in $Si_3N_4$-capped foils (Section 3.1)—is reinforced by the interstitial supersaturation sustained by the open specimen surface. An abundant supply of mobile self-interstitials ensures a high probability of double interstitial capture per divacancy, driving the complete transformation into overlapping, paired FFCDs capable of locking a stabilizing $I_2$ dimer within the defect core.

At temperatures above 350°C, the formation of {113} defects during irradiation in the ARM1300S facility ceases.

### 3.3. Structural Stabilization and Strain Compensation of Watkins $V_2$-2I Defects in Hot $Er^+$ Ion-Implanted Si

To investigate the structural behavior and thermal stability of point-defect aggregates under ion-implantation conditions, HRTEM combined with Geometric Phase Analysis (GPA) and image simulations was applied to *n*-type (0.5~Ω·cm) Cz-Si(001) substrates subjected to hot 2 MeV $Er^+$ ion implantation at 600 °C to a dose of $1 \times 10^{14}$ $cm^{-2}$. The choice of erbium ions was motivated by the fact that, at temperatures below 800 °C, erbium does not incorporate into the silicon crystal lattice by substituting for host Si atoms [24]. Consequently, a quasi-equilibrium is established between vacancies and self-interstitials without generating an excess of the latter.

As mentioned above, conventional first-principles calculations based on density functional theory (DFT) often predict that closely spaced (~5 Å [6]) vacancies and self-interstitial atoms undergo immediate, barrierless recombination at elevated temperatures. However, our experimental observations reveal the formation of a highly stable, ordered array of Watkins divacancies pinned by two [110]-split self-interstitials ($V_2$-2I) aligning along the (-113) habit plane, as documented in the cross-sectional HRTEM overview in Fig. 3(a).

This remarkable thermal stability—persisting at least up to 600 °C—finds its explicit physical origin in a localized strain-compensation mechanism operating within the defect core. The experimental GPA strain map along the $⍰_{yy}$ component in the (110) plane [Fig. 3(b)] displays a striking, highly ordered elastic topology: the accumulating Watkins divacancy cores manifest as a continuous white tensile strain band running strictly along the (-113) defect plane. This tensile core is symmetrically flanked on both sides by well-defined dark compressive strain bands originating from the anchoring [110]-split interstitial (Is) layers. This unique strain sandwich directly visualizes the micromechanical structure of the complex, where the severe compressive strain profile localized at the interstitial sites—measuring -4.0% and -3.0% in the extracted quantitative profile [Fig. 3(d)]—is almost perfectly counterbalanced by the internal +6.5% tensile relaxation field of the vacancy pocket. This near-complete mutual annihilation of long-range elastic fields minimizes the total strain energy of the crystal, effectively locking the $V_2$-2I complex against thermal annihilation and altering the chemical potential of the defect template.

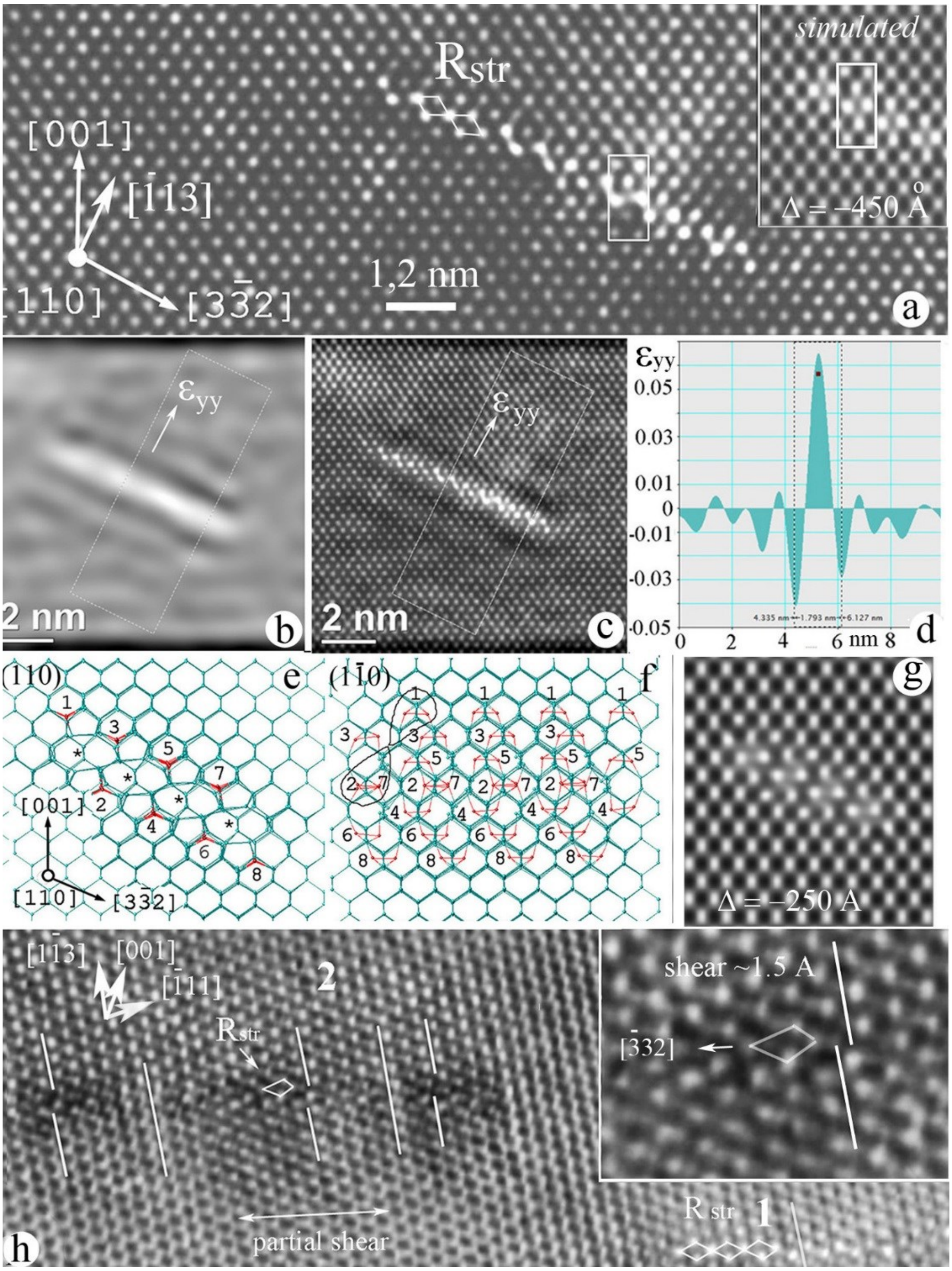

**Figure 3.** Comprehensive HRTEM and GPA strain characterization of the pinned Watkins divacancy array ($V_2$-2I) in the (-113) plane after hot $Er^+$ ion implantation at 600 °C, combined with atomistic modeling and image simulations. **(a)** Experimental HRTEM image of the stable $V_2$-2I defect configurations. **(b)** Localized GPA strain map $e_{yy}$ along the specified direction in the (110) plane, revealing a distinct white tensile strain band created by the divacancy cores along the (-113) plane, flanked on either side by dark compressive strain bands from the [110]-split interstitial atoms. **(c)** Experimental strain map superimposed on the HRTEM contrast for precise

spatial referencing. **(d)** Extracted GPA strain profile along the $e_{yy}$ component in the (110) plane, revealing a compressive strain of -4.0% and -3.0% at the two split-interstitial sites, structurally compensated by a +6.5% tensile relaxation at the $V_2$ core. **(e, f)** Atomistic structural V2-2I model developed in HyperChem 7.0 displayed in the [110] **(e)** and [1-10] **(f)** cross-sections, illustrating the positions of the divacancies (asterisks) and [110]-split self-interstitials (red spheres) along the defect-accumulating atomic chains. **(g)** HRTEM image simulated at a crystal thickness of 76 Å under a defocus of -250 Å, alongside the simulation at -450 Å (Scherzer defocus) shown as the inset in **(a)**—with the latter closely matching the experimental contrast layout. **(h)** Experimental HRTEM view capturing alternative defect configurations exhibiting the Rstr motif without shear (Defect 1) and accompanied by a partial planar shear of ~1.5 Å (Defect 2) confined within a 3 nm segment. The inset highlights an enlarged view of the displacement zone, showing that the rhombus motif is distorted strictly along the lateral bright spots corresponding to the displacement line (aligned with the divacancy core positions).

To establish the atomic-scale morphology responsible for this self-compensating strain profile, an atomistic structural $V_2$-2I model was constructed using HyperChem 7.0 within the valence force-field approximation. The created array of ordered, pinned Watkins divacancies is shown in Figs. 3(e) and 3(f) in two mutually perpendicular projections—on the (110) and (1-10) planes, respectively—enabling unambiguous visualization of the spatial distribution of the divacancies and the split-interstitials along the atomic chains at a spacing of 0.768 nm. Based on this model, HRTEM contrast simulations were executed at a fixed crystal thickness of 76 Å. The calculated HRTEM image under a Scherzer defocus of -450 Å demonstrates an excellent match with the experimental micrograph, as highlighted by the white rectangles in Figs. 3(a) and the insert herein. This rigorous contrast match strongly substantiates the validity of the underlying $V_2$-2I structural model. Full sets of simulated images for foil thicknesses of 76, 96, and 115 Å, covering a defocus range from -250 Å to -850 Å, are presented in the Supplemental Material. It should be noted that as the number of $V_2$-2I defects along the atomic chains decreases and the volume fraction of the surrounding perfect crystal at the edges of the {113} defects increases, the HRTEM contrast associated with the split self-interstitials weakens, and a distinct Rstr motif emerges [Fig. 3(a)].

It is important to note that alternative {113} defect configurations are also observed within the same specimen. As shown in Fig. 3(h), one of the selected defects (defect 2) exhibits a localized HRTEM contrast variation where the signature four-spot rhombus Rstr motif is preserved, but accompanied by a fractional shear of approximately 1.5 Å. This displacement is strictly confined within a narrow 3-nm segment along the (1-13) habit plane. Noteworthy, the inset on the right in Fig. 3(h) shows an enlarged view of this displacement zone, serving as direct visual confirmation of the crystallographic shear mechanism: the shifting atomic row directly overlaps the row in the adjacent (-111) plane. This spatial superposition alters the localized electron scattering paths, manifesting as a striking, well-resolved dark square containing two bright white dots. Moreover, this displacement occurs strictly along the lateral bright spots of the rhombus structure, distorting its symmetric configuration [Fig. 3h)]. This precise atomistic overlay serves as a vital kinetic link that bridges the early strain-compensated configuration with the highly reconstructed, sheared phase discussed hereafter.

### 3.4. Characterization of $O^+$ Ion-Implanted Defects and Localized Shear Relaxation via Cs-Corrected HRTEM and GPA

To evaluate the structural reorganization and chemical interaction of oxygen impurities with Watkins divacancy templates at elevated temperatures, *n*-type (4~Ω·cm) silicon substrates implanted with $O^+$ ions at room temperature were subjected to subsequent thermal annealing at 700 °C for 1.5 h. High-resolution structural assessment was executed using a Titan 80-300 microscope equipped with a probe Cs-corrector. The high-temperature treatment promotes the diffusion and decoration of the original $V_2$-2I clusters by oxygen atoms, manifesting as a persistent four-spot rhombus (Rstr) contrast configuration. Intriguingly, these oxygen-decorated arrays exhibit a localized asymmetry characterized by a distinctly enhanced brightness confined specifically to the lateral lattice spots of the rhombus [Fig. 4(a)].

Geometric Phase Analysis conducted along the $⍰_{yy}$ strain component in the (110) plane [Fig. 4(b)] highlights two distinct structural states (Defects 1 and 2) within the same irradiated template. Defect 1 maintains a symmetric Rstr topology without any planar displacement and exhibits a near-zero strain profile. This absolute absence of long-range elastic fields provides rigorous experimental proof of the precise internal compensation of the compressive strain generated by the surrounding split-interstitial atoms by the tensile relaxation field of the core Watkins divacancy at an early stage of point-defect clustering.

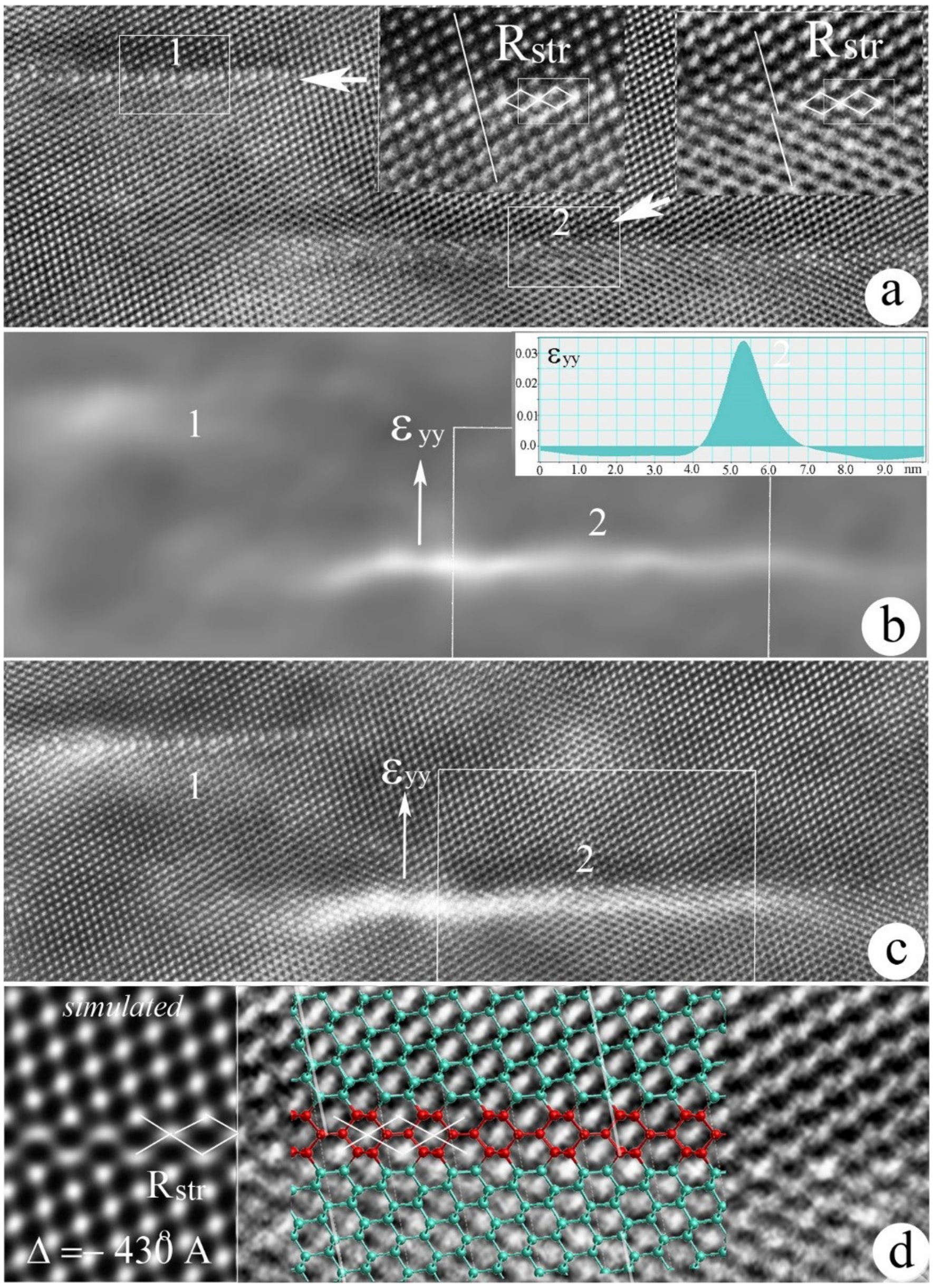

**Figure 4.** Cs-corrected HRTEM, Geometric Phase Analysis (GPA) strain mapping, and DFT overlay validation of {113} defects in oxygen-implanted silicon after subsequent thermal annealing at 700 °C. **(a)** High-resolution TEM image showing the persistent four-spot rhombus Rstr configurations

with distinctly enhanced brightness at the lateral spots due to oxygen decoration. **(b)** Corresponding experimental strain map $e_{yy}$ derived by GPA. **(c)** Experimental strain map superimposed on the HRTEM contrast for precise spatial referencing. Defect 1 exhibits near-zero strain profiles, demonstrating the precise mutual compensation of the compression fields from the split-interstitial atoms by the tensile relaxation field of the core Watkins divacancy within the initial $V_2$-2I cluster. Conversely, Defect 2 undergoes a local planar shift and displays a tensile strain component of +3% (0.03), reflecting the bond stretching induced by the localized hexagonal phase visible in the defect cross-section. **d**) Superimposed DFT model on the experimental HRTEM contrast of Defect 2, demonstrating an exact coincidence of all calculated and experimental atomic columns when the new H-$Si_{113}$ model is superimposed on the shared-displacement core (the rigorous derivation and 3D clathrate topology of this model are presented in Section 4). The inset shows a simulated HRTEM image derived from a DFT model with a defocus of -430 Å and a specimen thickness of 62 Å.

In contrast to Defect 1, Defect 2 transitions via a localized Shockley-type planar shift along the (113) habit plane and accumulates a pronounced tensile strain of +3% (0.03). This significant tensile component directly quantifies the structural expansion and bond stretching accommodated by the localized hexagonal phase embedded within the clathrate core of the new H-$Si_{113}$ configuration. Finally, the structural integrity of this sheared phase is verified in Fig. 4(c), where a direct overlay of the new 304-atom density functional theory (DFT) model onto the experimental Cs-corrected HRTEM contrast yields an exact spatial coincidence for all calculated and experimental atomic column positions. The inset shows a simulated HRTEM image derived from our DFT model—calculated at a defocus of -430 Å and a specimen thickness of 62 Å—, which accurately reproduces the characteristic Rstr motif, observed at the final transformation stage of the pinned Watkins divacancy complex.

### 3.5. Unified Mechanism of Defect Stabilization Across Irradiation and Implantation Regimes

An exact coincidence of all calculated and experimental atomic columns when the new H-$Si_{113}$ model is superimposed on the shared-displacement core confirms the central concept of the present work: the structural transformation of the pinned Watkins divacancy ($V_2$-2I) proceeds at all stages strictly within the second coordination sphere (~5 Å). This spatial confinement is enabled by the localization of $<110>$-split self-interstitials and $V_2$ cores in adjacent {111} planes—which suppresses their mutual annihilation via internal elastic strain-field compensation. Fundamentally, this stabilization pathway is governed by the magnitude of the Jahn-Teller distortion of the divacancy, which, as established by Watkins [17], reaches its maximum in *n*-type Si (exhibiting $C_{2h}$ symmetry).

Comparing our experimental conditions reveals a clear hierarchy of defect stability:

1. In $Si_3N_4$-capped Fz-Si subjected to 400 keV electron irradiation, strong vacancy supersaturation coupled with a deficit of self-interstitials minimizes the stability of $V_2$-2I clusters, leading to dominant recombination even at room temperature.
2. Conversely, under conditions of interstitial supersaturation—such as in the open-surface tensile-strained Si layer of the GeSi/Si heterostructure irradiated at 1250 keV—the thermal stability of the $V_2$-2I configuration increases substantially, persisting up to 350 °C.
3. Finally, the maximum thermal stability (up to 700 °C) is achieved via $Er^+$ and $O^+$ ion implantation into *n*-type Si.

Taken together, these four experimental scenarios complement one another remarkably well. They capture the complete evolutionary sequence of the defect template—from the primary clustering of divacancies and their elastic pinning by split self-interstitials, to the emergence of the cooperative fractional Shockley shear $b= a/16<332>$ along the divacancy localization sites that stabilizes the reconstructed phase. To uncover the exact atomic-scale energetics and three-dimensional bond topology driving this final sheared state, we now turn to first-principles DFT supercell modeling.

## 4. Density Functional Theory Modeling and 3D Clathrate Topology of the Reconstructed $H\text{-}Si_{113}$ Defect Core

In the early stages of this work (2013), the application of first-principles calculations was directed toward investigating the thermodynamic parameters of point defects—divacancies ($V_2$), $<110>$ -split self-interstitials (I), di-interstitials ($I_2$), and the primary ($V_2$-I) complex—that could be involved in the formation of the basic Watkins configuration and its subsequent transformation. These foundational simulations were performed within the Density Functional Theory (DFT) framework utilizing the VASP software package under the Generalized Gradient Approximation with Projector Augmented-Wave pseudopotentials (GGA PAW). The calculations employed intermediate-sized supercells containing 64 atoms to map the structural relaxation of the primary point defects. These data, compiled as a comprehensive formation energy matrix in the Supplemental Material (Section S4, Table S1), provided the essential energetic benchmarks indicating that the local strain environment surrounding the tightly correlated ($V_2$-I) state effectively suppresses immediate mutual annihilation—thereby serving as the structural precursor for extended clustering. Notably, these VASP computations establish that the trapping of the first self-interstitial reduces the $V_2$ formation energy by 0.5–0.7 eV.

Expanding upon these primary point-defect benchmarks to determine the electronic structure, thermodynamic stability, and long-range configuration of the advanced macroscopically sheared phase, state-of-the-art DFT calculations were subsequently conducted for the fully developed cluster. To eliminate artificial long-range image interactions and accurately account for complex, multi-layered bond rearrangements, a large, structurally rigid silicon supercell consisting of 304 atoms was constructed and relaxed using the SIESTA code. Total-energy minimization and subsequent lattice relaxations focused on representing both the (110) transverse projection and the internal atomic configuration along the {113} defect plane. The initial structural data were derived from atomic configurations previously obtained via empirical valence force-field simulations in HyperChem 7.0—specifically, overlapping four-fold coordinated defect (FFCD) layers, in which bond-switching processes lead to the formation of a stable di-interstitial ($I_2$) dimer within the vacant volume of a Watkins divacancy [Figs. 5(a) and 5(b)].

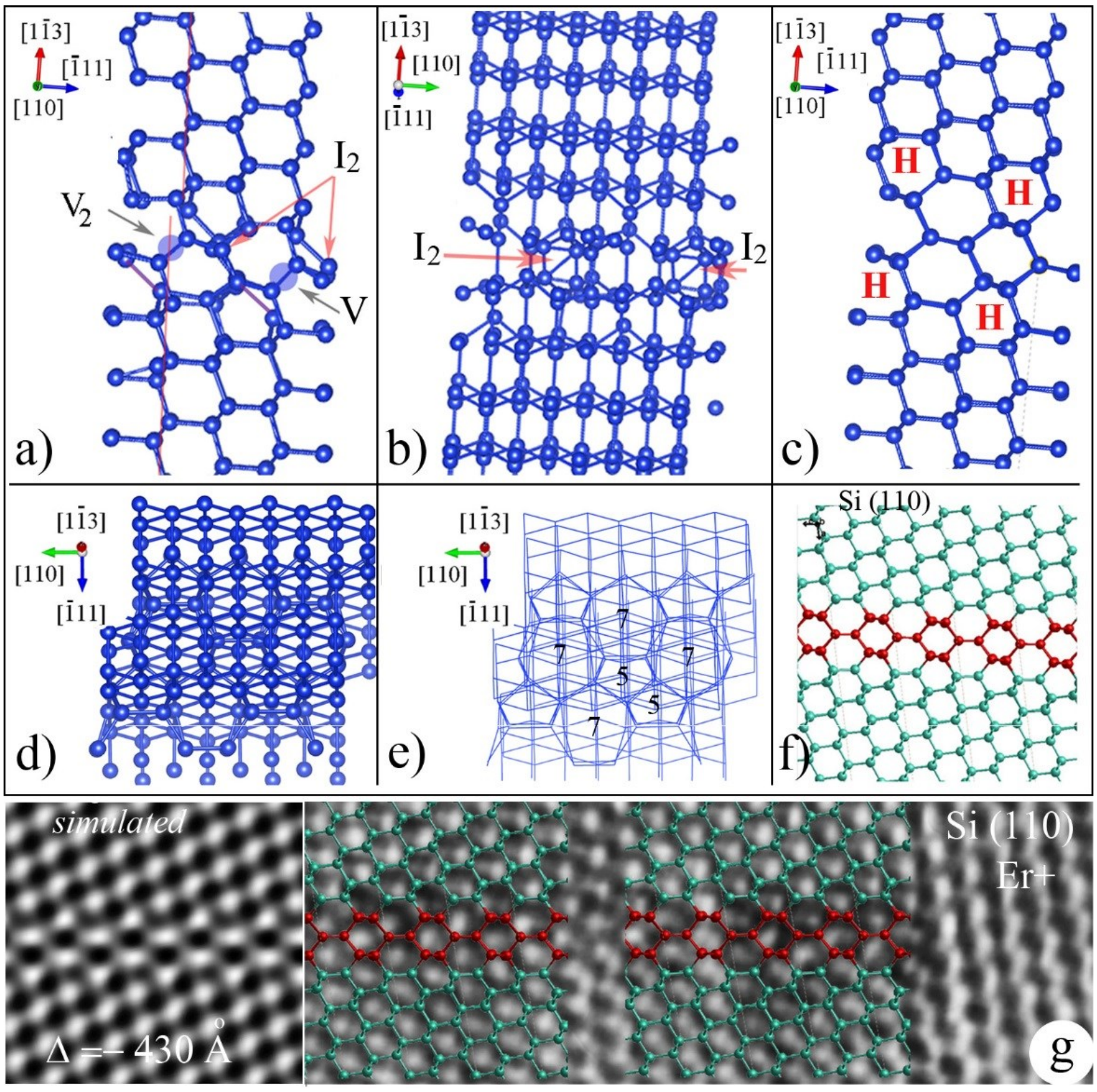

**Figure 5.** Modified DFT calculations of ordered $V_2$-2I clusters in the (1-13) plane after transformation into a divacancy–di-interstitial structure ($V_2$-$I_2$). **(a, b)** Initial $V_2$-$I_2$ model relaxed in HyperChem 7.0 shown in (110) cross-section **(a)** and on slightly tilted (-111) plane **(b)** for $I_2$ visualization. Large gray circles in **(a)** indicate the positions of $V_2$; red arrows point to the $I_2$ pairs. **(c–e)** DFT-relaxed model demonstrating the emergence of the hexagonal H-$Si_{113}$ cell in the (110) cross-section **(c)** and the clathrate 5/7 structure in the (1-13) plane shown with and without atoms, respectively **(d, e)**. An extended H-$Si_{113}$ lattice structure obtained by translating the calculated elementary supercell (304 atoms) is displayed in **(f)**, which was subsequently utilized for HRTEM image calculations. **(g)** Experimental HRTEM image of a (1-13) defect with shared displacement in Si implanted with $Er^+$ ions at 600 °C, shown with the superimposed H-$Si_{113}$ atomic model. The inset is a simulated HRTEM image obtained using the DFT-relaxed H-$Si_{113}$ model.

Upon complete spin-polarized SIESTA relaxation, the 304-atom model reveals a profound collective reconstruction of the broken silicon bonds within the second coordination sphere—effectively eliminating traditional dangling-bond states. In the (110) cross-sectional view [Fig. 5(c)], the structural relaxation drives the emergence of well-defined, localized hexagonal H-$Si_{113}$ cells. Concurrently, a bird's-eye analysis strictly confined to the (1-13) habit plane [Fig. 5(d, e)] demonstrates that the reconstructed defect core does not remain planar, but rather develops a highly stable, three-dimensional clathrate-like topology composed of interconnected multi-membered atomic rings. This non-planar distortion provides a highly efficient strain-relief channel for the host silicon matrix.

To generate realistic templates for subsequent high-resolution contrast verification, the fully relaxed elementary 304-atom cell was systematically translated along the defect plane to yield an extended, continuous H-$Si_{113}$ lattice array [Fig. 5(f)]. The definitive proof of this theoretical framework is demonstrated in Fig. 5(g), where the direct spatial superposition of the translated DFT model onto the experimental HRTEM contrast of defects formed under $Er^+$ ion implantation yields an exceptional, atom-for-atom spatial coincidence across all dark atomic columns.

To evaluate the relative thermodynamic profiles of these configurations, the calculated formation energies under both the Generalized Gradient Approximation (GGA) and the Local Density Approximation (LDA) were directly compared to the benchmark interstitial-type {113} defect model established by Takeda. The DFT (GGA) calculations reveal that the formation energy of the newly developed multi-layered $H\text{-}Si_{113}$ structure is approximately 55 $meV/Å^2$ for a calculation cell size of 120 Å along the <332> direction, which does not show thermodynamic superiority over the lower formation energy of ~30 $meV Å^2$ obtained for the Takeda configuration of the same cell size. A comparison of the new $H\text{-}Si_{113}$ and Takeda’s models as well as their thermodynamic parameters as a function of the calculation cell size along the <332> direction is presented in the Supplemental Material, Section S5, Figs S4 and S5. This energetic discrepancy is explicitly attributed to the structural complexity and multi-layered morphology of the $H\text{-}Si_{113}$ core. While the Takeda structure within the {113} habit plane consists of isolated, single interstitial atomic chains anchored to the diamond matrix via alternating five- and seven-membered rings, our model accommodates overlapping, stacked defect planes that inherently introduce a higher localized elastic strain penalty. Comprehensive 3D visualizations of the initial $V_2\text{-}I_2$ and DFT-relaxed model including Takeda structure rendered in VESTA software are provided by Ancillary files in addition to the Supplemental Material.

However, it is critical to emphasize that defect stabilization under the high-intensity irradiation or ion-implantation regimes investigated herein is primarily governed by kinetic trapping and local strain-compensation barriers, rather than purely absolute thermodynamic minima. Furthermore, while the Takeda configuration exhibits an optimized topological bond form visible in the traditional (110) cross-section, it is essential to clarify that our DFT model in the (110) projection does not directly display the clathrate structure—and therefore remains inherently invisible as a geometric lattice pattern in HRTEM images along this axis. Instead, the presence of this clathrate topology is indirectly observed via localized strain contrast within the sheared region of the defect—particularly under non-optimal defocus conditions—and becomes more pronounced with increased sample thickness due to enhanced dynamical scattering from the distorted sub-layers. While the structural validation relies on the exact spatial coincidence of the visible atomic columns, a direct geometric resolution of this multi-layered clathrate topology would require alternative crystalline sections imaged with an advanced sub-picometer electron-probe resolution.

## Conclusions

In summary, this work provides a comprehensive experimental and theoretical validation of the foundational Watkins model regarding the pinning of divacancies by self-interstitials ($V_2\text{-}2I$) in silicon, mapping its complete atomistic evolution into the extended hexagonal $H\text{-}Si_{113}$ phase. By systematically combining *in situ* and aberration-corrected HRTEM, quantitative Geometric Phase Analysis (GPA) strain mapping, HRTEM image simulations, and first-principles density functional theory (DFT) calculations (VASP and SIESTA), we have arrived at the following core conclusions:

1. **Mass-Invariance and Structural Universality of the Defect Template:** The kinetic and structural pathway governing divacancy–interstitial clustering is fundamentally invariant to the projectile mass. Regardless of whether the diamond lattice is modified by heavy $Er^+$ ions (at a dose of $1 \times 10^{14}$ $cm^{-2}$), light $O^+$ ions (at a dose of $3.7 \times 10^{14}$ $cm^{-2}$), or high-energy (400–1250 keV) electron irradiation, the atomic rearrangement consistently converges toward remarkably identical intermediate and final configurations.

2. **Elastic Strain Compensation as the Origin of High Thermal Stability:** Quantitative GPA strain mapping successfully resolves the long-standing historical contradiction with conventional unrelaxed DFT models, which typically predict immediate, barrierless defect annihilation. We demonstrate a near-perfect atomic-scale elastic strain compensation operating within the defect core: the severe localized compressive strain fields exerted by the anchoring pair of <110> -split self-interstitials ($⍰_{yy}$ = -4% and -3%) effectively counterbalance the internal tensile expansion ($⍰_{yy}$ = +6.5%) induced by the inward relaxation of the $V_2$ cavity. This micromechanical stabilization traps the complex in a deep, metastable potential well—preserving the pinned Watkins configuration up to high thermal annealing temperatures of 700 °C.

**3. Kinetics of Point-Defect Clustering under Vacancy Supersaturation and HRTEM Fingerprints:** Under 400 keV electron irradiation, primary divacancies systematically group along atomic chains within {113} planes (at 40 s) and are subsequently stabilized by self-interstitials attached to one side of the divacancies—forming V2–I complexes (at 120 s). This initial clustering stage manifests in HRTEM images as a symmetric, rhomboid-shaped contrast (Rstr) consisting of four bright spots, with two horizontal lateral spots exhibiting enhanced brightness—a configuration that preserves the underlying atomic-chain geometry of the ideal silicon lattice. This motif serves as a direct visual indicator of a divacancy core within an extended {113} defect, while its lateral intensity increases significantly in oxygen-rich matrices due to the capture of migrating interstitial oxygen (Oi) at dangling bonds. Upon reaching an irradiation time of 900 s, this system of V2–I clusters—facing a persistent deficit of self-interstitials due to Si3N4 surface sinks—becomes unstable and undergoes partial recombination, as the low interstitial concentration prevents the formation of overlapping, paired FFCDs needed to accommodate a stabilizing I2 dimer. Concurrently, intense electronic ionization induced by the 400 keV electron beam effectively suppresses low-symmetry Jahn–Teller distortions within the divacancy core, further increasing the probability of primary cluster annihilation.

**4. Domain-Localized Shockley Shear Mechanism:** The advanced macrostructural transition from the symmetric Rstr intermediate into the extended, macroscopically sheared H-Si113 phase is driven by a cooperative Shockley partial dislocation glide. This relaxation is characterized by a small fractional Burgers vector of b = a/16 <332> —yielding the directly measured ~1.5Å lateral translation of the intersecting {111} planes. In specimens with wide defect ribbons, this sliding can be restricted to localized domains due to the pinning effects of impurity decoration. This domain localization segments and dissipates the long-range elastic fields, preventing complete lattice collapse and resulting in a uniform (+3.5%) tensile strain localized strictly within the transformed plane.

3. **Theoretical Validation and Clathrate Topology:** Rigorous DFT supercell calculations successfully validate the experimental micrographs. VASP computations establish that the trapping of the first self-interstitial reduces the $V_2$ formation energy by 0.5–0.7 eV. For the fully developed H-$Si_{113}$ phase, the 304-atom SIESTA relaxation reveals that the reconstructed defect core develops a highly stable, three-dimensional clathrate-like topology composed of interconnected 5/7 atomic rings. Although this multi-layered clathrate arrangement carries a higher localized elastic strain penalty than the benchmark Takeda model (yielding a formation energy of 55 $meV/Å^2$ versus 30 $meVÅ^2$ for a 120 Å supercell along < 332>), its stabilization is explicitly governed by kinetic trapping and local strain-compensation barriers inherent to the highly non-equilibrium irradiation and implantation regimes.

## Acknowledgements

During the preparation of this work, the authors used the AI assistant Gemini (Google) to improve the readability, grammar, and academic English phrasing of the manuscript. After using this tool, the authors reviewed and edited the content as needed and take full responsibility for the content of the published article.

The authors express their sincere gratitude to Dr. K. K. Abgaryan and Dr. I. Supryadkina from the Federal Research Center 'Computer Science and Control' of the Russian Academy of Sciences (VTs RAN, Moscow) for their pioneering calculations of the formation energy transitions within the primary Watkins divacancy core. The authors also gratefully acknowledge Dr. R. Zhachuk for computational assistance in the technical execution of the 304-atom supercell DFT (GGA/LDA) models for the hexagonal $H\text{-}Si_{113}$ phase and Takeda's {113} defect structure.

One of the authors (L.I.F.) wishes to express deep personal gratitude to Dr. A. Chuvilin for providing the MUSLI program for high-resolution transmission electron microscopy image simulations and for his comprehensive, long-standing academic support over many years.

The authors also wish to formally acknowledge Samsung Electronics and the electron microscopy team at the Korea Basic Science Institute (KBSI, Daejeon)—specifically Dr. Youn-Joong Kim, Dr. Young-Min Kim, and Dr. Jin-Gyu Kim—for their support and collaboration during the joint research project in 2005. This collaboration enabled high-temperature *in situ* experiments on strained GeSi/Si(001) heterostructures using the JEM-ARM1300S, which provided critical insights into divacancy–interstitial cluster stability.

This work was supported by the Russian Science Foundation (project 23-72-30003).

### References

**1.** M. Tang, L. Colombo, J. Zhu, and T. Diaz de la Rubia, Intrinsic point defects in crystalline silicon: Tight-binding molecular dynamics studies of self-diffusion, interstitial-vacancy recombination and formation volumes, Phys. Rev. B **55**, 279 (1997).

**2.** M. T. Zawadzki, W. Luo, and P. Clancy, Tight-binding molecular dynamics study of vacancy-interstitial annihilation in silicon, Phys. Rev. B **63**, 205205 (2001).

**3.** R. M. Fleming, C. H. Seager, D. V. Lang, E. Bielejec, and J. M. Campbell, A bistable divacancy-like defect in silicon damage cascades, J. Appl. Phys. **104**, 083702 (2008).

**4.** L. I. Fedina, S. A. Song, A. L. Chuvilin, A. K. Gutakovskii, and A. V. Latyshev, On the mechanism of {113} defect formation in Si, in *Microscopy of Semiconducting Materials*, edited by A. G. Cullis and J. L. Hutchison, Proceedings of the 14th Conference (April 11–14, 2005, Oxford, UK).

**5.** L. K. Béland and N. Mousseau, Long-time relaxation of ion-bombarded silicon studied with the kinetic activation-relaxation technique: Microscopic description of slow aging in a disordered system, Phys. Rev. B **88**, 214201 (2013).

**6.** K. Sueoka and H. Fukuda, Theoretical study on Frenkel pair formation and recombination in single crystal silicon, J. Cryst. Growth **520**, 1 (2019).

**7.** A. Hamedani, J. Byggmästar, F. Djurabekova, G. Alahyarizadeh, R. Ghaderi, A. Minuchehr, and K. Nordlund, Insights into the primary radiation damage of silicon by a machine learning interatomic potential, Mater. Res. Lett. **8**, 364 (2020).

**8.** J. W. Corbett and G. D. Watkins, Production of divacancies and vacancies by electron irradiation of silicon, Phys. Rev. **138**, A555 (1965).

**9.** G. D. Watkins, in *Proceedings of the Symposium on Radiation Effects in Semiconductor Components* (Toulouse, France, March 1967).

**10.** G. D. Watkins, in *Radiation Effects in Semiconductors*, edited by F. L. Vook (Plenum Press, New York, 1968), p. 67.

**11.** I. Arimura and R. R. Freeman, Rapid annealing in *n*-type silicon following pulsed 10 MeV electron irradiation, J. Appl. Phys. **40**, 2570 (1969).

**12.** R. D. Harris and G. D. Watkins, in *Proceedings of the 13th International Conference on Defects in Semiconductors* (Coronado, 1984), edited by L. C. Kimerling and J. M. Parsey, Jr. (The Metallurgical Society of AIME, Warrendale, PA, 1985), p. 799.

**13.** L. Fedina, J. van Landuyt, J. Vanhellemont, and A. Aseev, Observation of vacancy clustering in Si crystals during *in situ* electron irradiation in a high voltage electron microscope, Mater. Res. Soc. Symp. Proc. **404**, 189 (1995).

**14.** L. Fedina, A. Gutakovskii, A. Aseev, J. Van Landuyt, and J. Vanhellemont, Intrinsic point defect clustering in Si: a study by HVEM and HREM *in situ* electron irradiation, in *In-Situ Microscopy in Materials Research: Leading International Research in Electron and Scanning Probe Microscopies*, edited by P. L. Gai (Kluwer Academic, Boston, 1997), p. 63.

**15.** L. Fedina, A. Gutakovskii, and A. Aseev, *In situ* HREM irradiation study of an intrinsic point defects clustering in FZ-Si, Cryst. Res. Technol. **35**, 775 (2000).

**16.** J. P. Goss, P. R. Briddon, and R. Jones, Calculated properties of a {113} planar vacancy aggregate in Si, J. Phys.: Condens. Matter **16**, 3311 (2004).

**17.** G. D. Watkins and J. W. Corbett, Defects in irradiated silicon: Electron paramagnetic resonance of the divacancy, Phys. Rev. **138**, A543 (1965).

**18.** A. Chuvilin and U. Kaiser, On the peculiarities of CBED pattern formation revealed by multislice simulation, Ultramicroscopy **104**, 73 (2005).

**19.** O. K. Al-Mushadani and R. J. Needs, Free-energy calculations of intrinsic point defects in silicon, Phys. Rev. B **68**, 235205 (2003).

**20.** S. Takeda, M. Kohyama, and K. Ibe, Interstitial defects on {113} in Si and Ge: Line defect configuration incorporated with a self-interstitial atom chain, Philos. Mag. A **70**, 287 (1994).

**21.** F. Cargnoni, C. Gatti, and L. Colombo, Formation and annihilation of a bond defect in silicon: An *ab initio* quantum-mechanical characterization, Phys. Rev. B **57**, 170 (1998).

**22.** J. Kim, F. Kirchhoff, W. G. Aulbur, J. W. Wilkins, F. S. Khan, and G. Kresse, Thermally activated reorientation of di-interstitial defects in silicon, Phys. Rev. Lett. **83**, 1990 (1999).

**23.** A. Aseev, L. Fedina, D. Hoehl, and H. Bartsch, *Clusters of Interstitial Atoms in Silicon and Germanium* (Akademie Verlag, Berlin, 1994).

**24.** Y. S. Tang, Z. Jingping, K. C. Heasman, and B. J. Sealy, Lattice locations of erbium implants in silicon, Solid State Commun. **72**, 991 (1989).

# SUPPLEMENTAL MATERIAL

**To the paper**

# Mass-Invariant Transformation of Pinned Divacancy-Interstitial Clusters into Hexagonal {113} Phase in ion implanted and Electron irradiated Si: In situ HRTEM, GPA Study and DFT calculations

*L. Fedina[1], A. Gutakovskii[1], N. Zakharov[2], N. Sobolev[3]*

*Dedicated to Academician A.L. Aseev on the occasion of his 80th birthday*

[1] Rzhanov Institute of Semiconductor Physics, Lavrentiev Av. 13, Novosibirsk 630090, Russia; [2]Max Planck Institute of Microstructure Physics, Halle 06120, Germany; [3]Ioffe Physico-Technical Institute 194021 St. Petersburg, Russia

fedina@ isp.nsc.ru

## Section S1. Thickness–Defocus HRTEM Simulation Maps and the Wave-Optical Origin of the Invariant Rstr Contrast Motif

To rigorously validate the atomistic models of radiation-induced defect evolution presented in the main text, comprehensive maps of simulated HRTEM images were calculated using the proprietary **MUSLI** software package (developed by Dr. A. Chuvilin) for the operating parameters of the JEM-4000EX microscope (400 keV). The simulations cover foil thicknesses from 76 Å to 134 Å across a defocus range from -250 Å to -850 Å, systematically tracing the structural sequence from pure ordered Watkins divacancies $V_2$ (including sponge-like vacancy chains) to single-interstitial $V_2$-I and double-interstitial $V_2$-2I pinned complexes, and finally to paired four-fold coordinated defects (FFCDs) (Fig.S1).

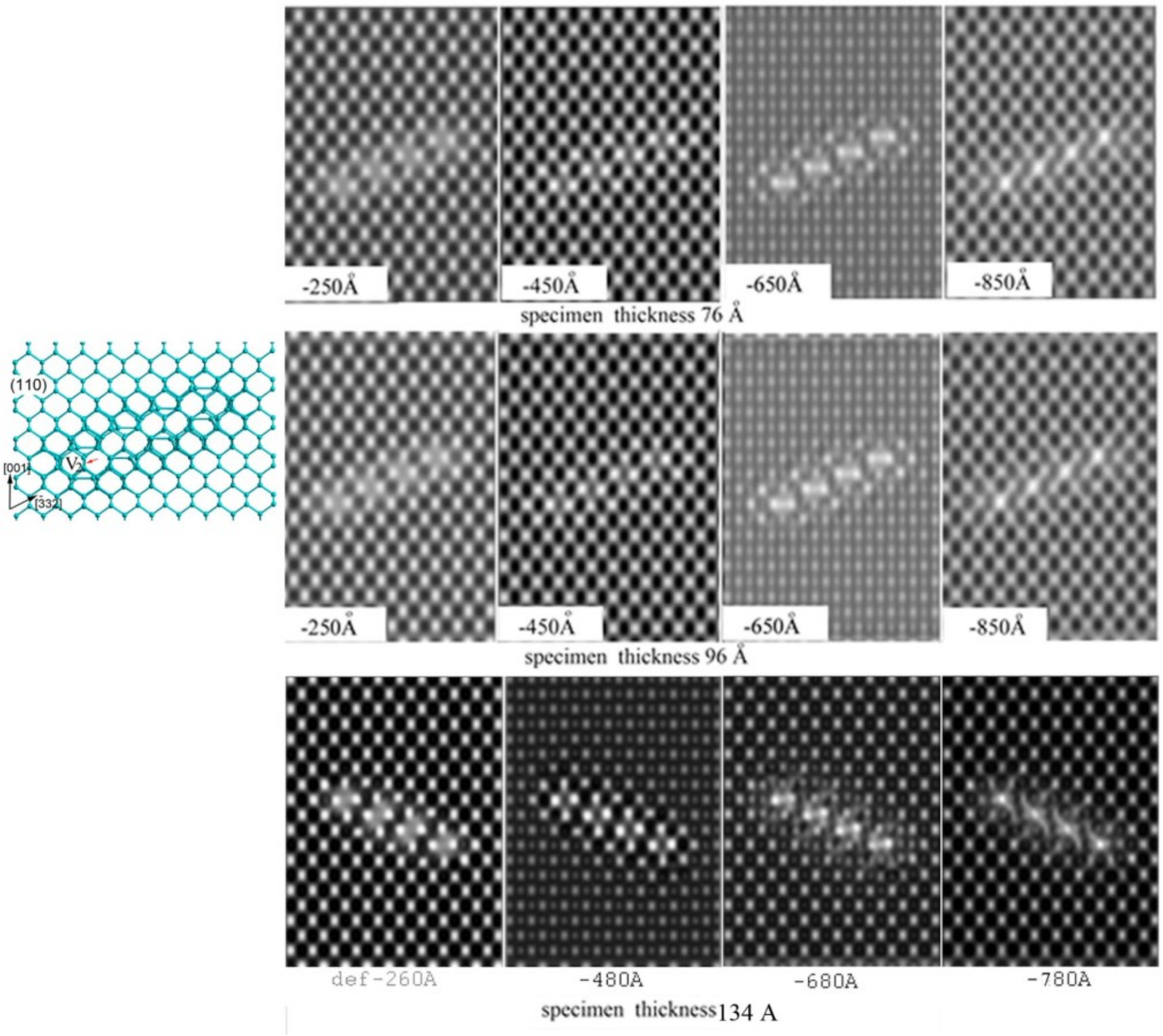

a)

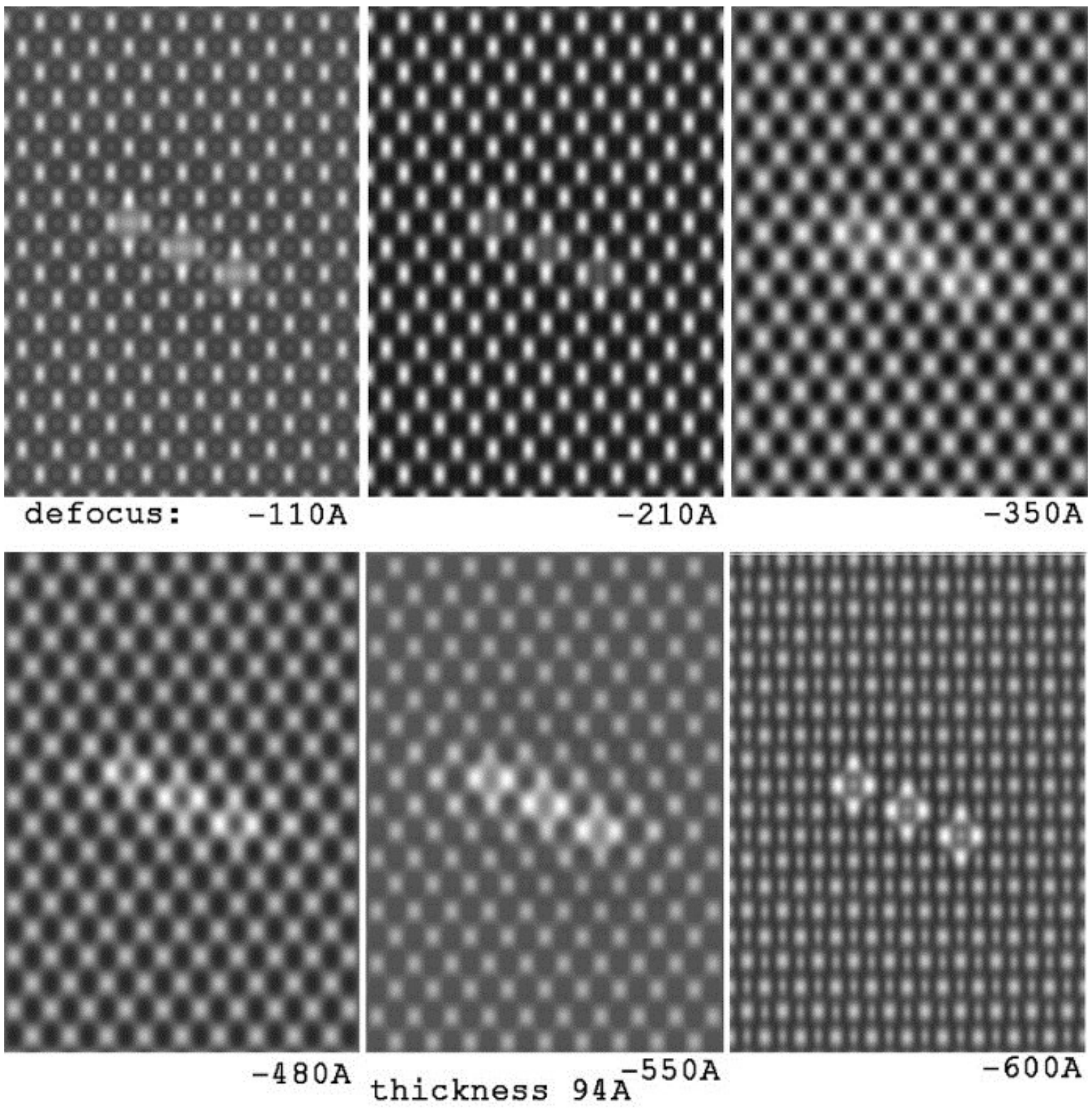

defocus: −110A
−210A
−350A
−480A
−550A
−600A
thickness 94A

b)

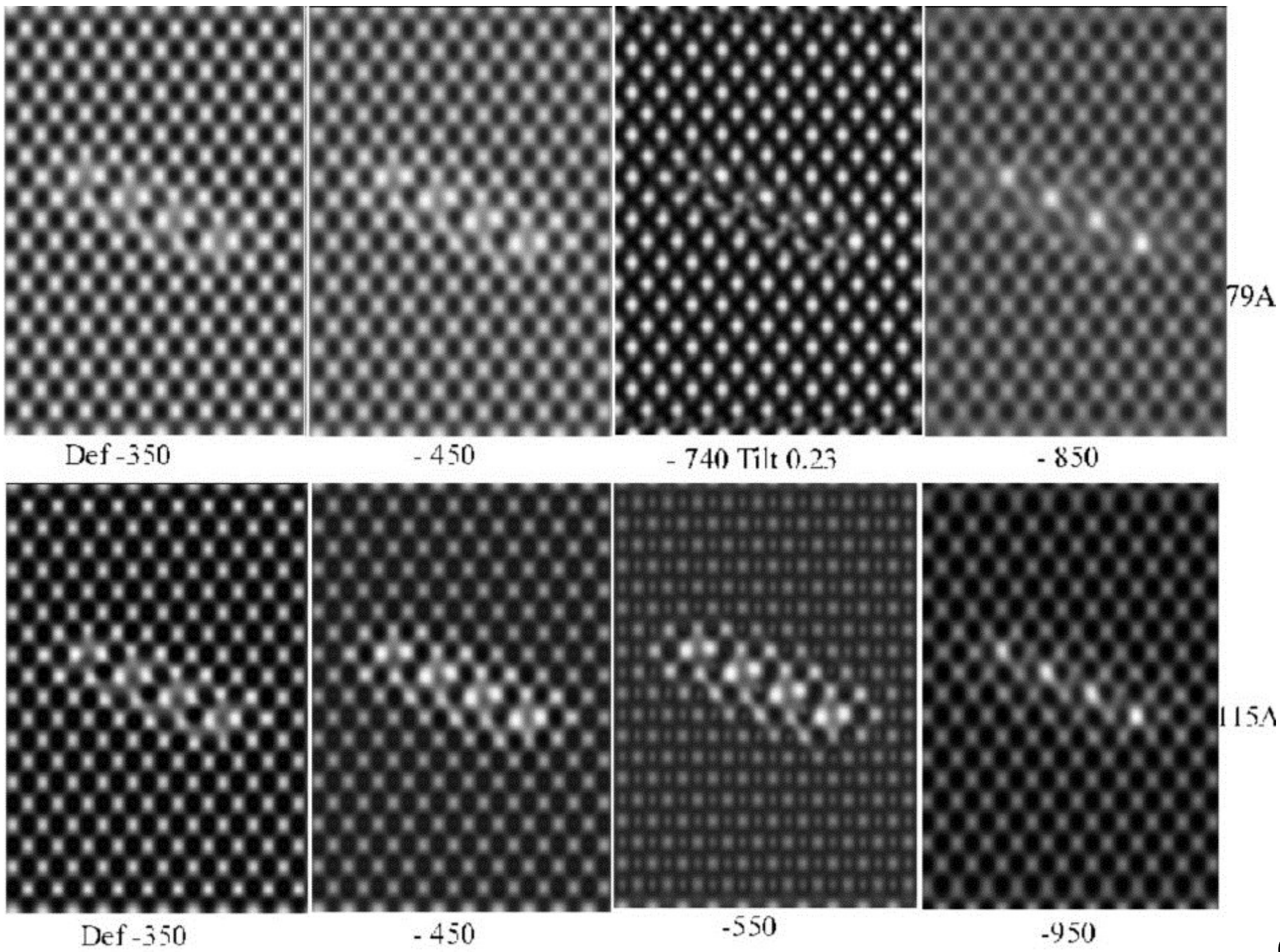

Def -350
- 450
- 740 Tilt 0.23
- 850
79A
Def -350
- 450
-550
-950
115A

c)

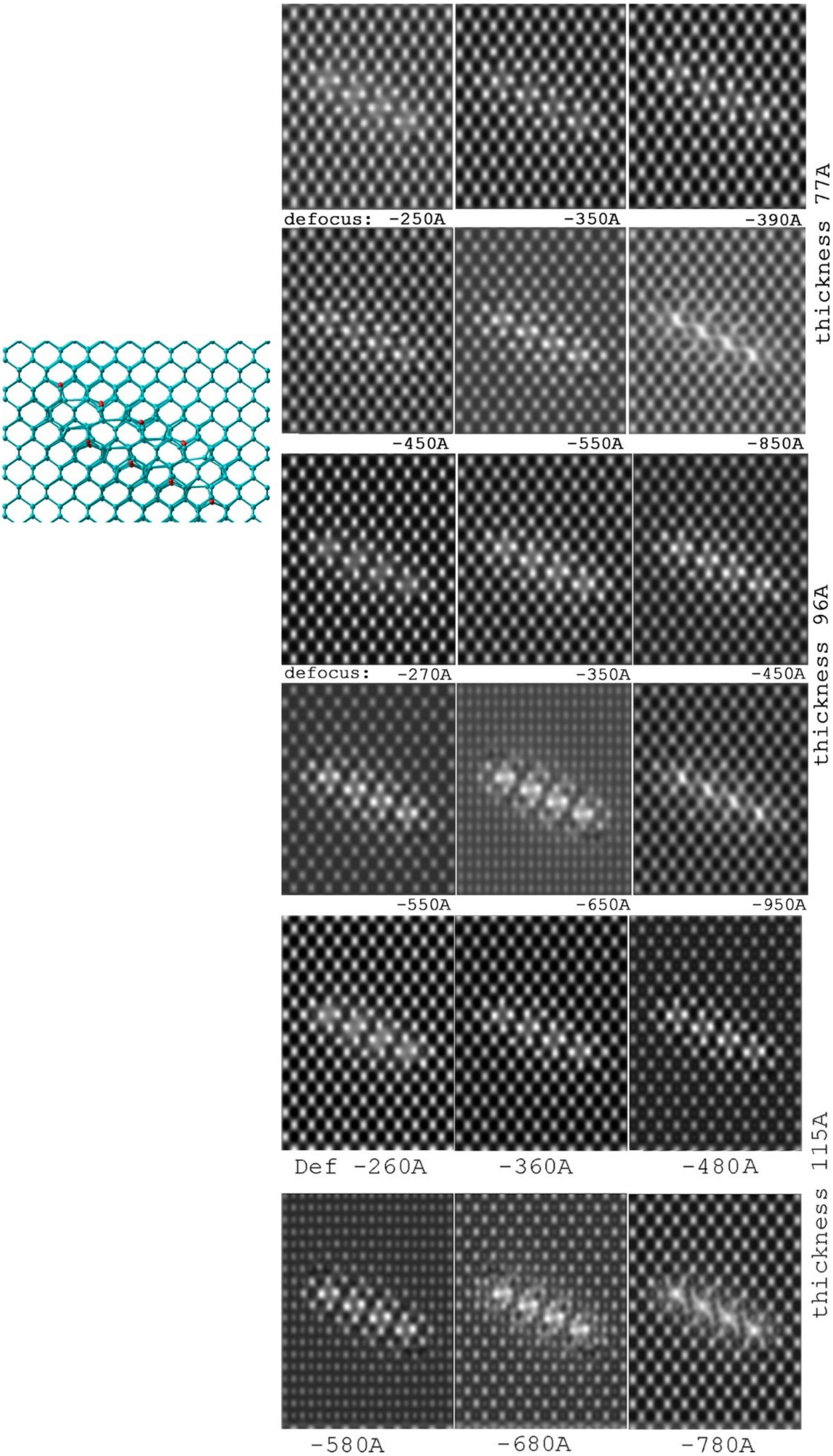

thickness 77A
defocus: -250A
-350A
-390A
-450A
-550A
-850A
thickness 96A
defocus: -270A
-350A
-450A
-550A
-650A
-950A
thickness 115A
Def -260A
-360A
-480A
-580A
-680A
-780A

d)

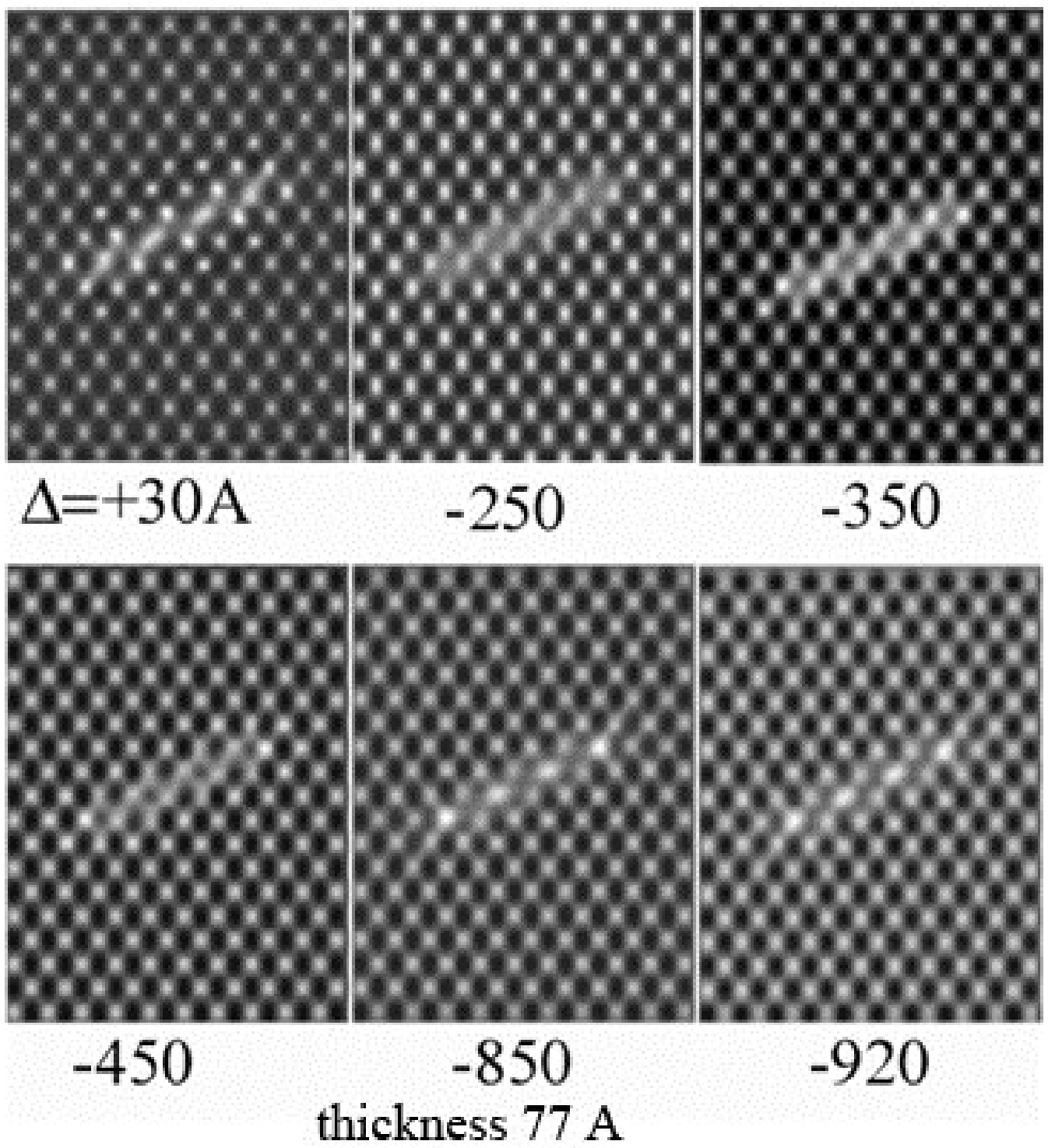

e)

**Figure S1.** Simulated thickness–defocus HRTEM image maps illustrating the contrast evolution of ordered {113} defect configurations for the electron beam energy 400 KeV: **(a)** pure V2 chains, (**b**) sponge-like (Si-V-V-Si-V-V-Si..) vacancy chains; **(c)** V2-I complexes after the first attachment of a [110]-split self-interstitial, **(d)** V2-2I complexes, **(e)** fully transformed paired FFCD networks

## Wave-Optical Interpretation of Defocus- and Thickness-Dependent Contrast

A systematic inspection of the simulated maps reveals two distinct imaging regimes governed by the contrast transfer function (CTF) of the objective lens, alongside remarkable contrast robustness across varying specimen thicknesses:

1. **Near-Scherzer Defocus (Δf ≈ −450 Å to −610 Å) — Direct Projected Potential Regime:** At Scherzer defocus, the CTF exhibits a broad, uniform passband without phase reversal for the primary {111} lattice spacing of silicon ($d$ = 3.14 Å). Consequently, the image directly reflects the projected electrostatic potential: atomic columns appear dark, whereas open channels appear bright. Because $V_2$ clusters partially (50%) remove atoms along the ⟨110⟩ chains, they produce a local potential decrease and appear as brighter columns. Conversely, the pinned ⟨110⟩-split self-interstitials (Is) occupy adjacent atomic columns along the beam direction and introduce subtle column elongations of 0.5–0.7 Å depending on the local concentration of pinned interstitials. The high spatial frequencies associated with these small displacements lie beyond the point-to-point resolution limit of the microscope and are damped by the CTF envelope, rendering individual Is configurations nearly invisible near Scherzer conditions.

2. **Strong Underfocus (Δf ≈ −850 Å to −950 Å) — Phase Inversion and Sensitivity to the Second Coordination Sphere:**

Upon shifting to stronger underfocus values of −850 Å and −950 Å, two wave-optical effects fundamentally alter the image formation. First, the CTF undergoes phase reversal for the fundamental {111} reflections, shifting the interference intensity maxima away from the atomic columns and directly into the open channels of the diamond silicon lattice. This phase shift generates the characteristic four-spot rhombus ($R_{str}$) motif, while the persistent potential deficit at the $V_2$ core selectively enhances the brightness of the two horizontal lateral spots. Second, the primary passband of the CTF at −850 Å to −950 Å shifts toward lower spatial frequencies corresponding to real-space periodicities of 4–6 Å—which matches the exact diameter of the **second coordination sphere** (~5 Å) surrounding the defect core. Because $V_2$–I, $V_2$–2I, and paired FFCD configurations share an almost identical outer elastic strain shell at this spatial scale, all of these intermediate states produce a universally invariant $R_{str}$ contrast pattern at $\Delta f \approx -850$ Å to −950 Å.

3. **Robustness Across Specimen Thicknesses (76–134 Å):**
   Extending the contrast simulations to thicker foils (115 Å and 134 Å) confirms that the core contrast features associated with the divacancy arrays remain remarkably insensitive to specimen thickness variations across the entire evaluated range. Even at 115–134 Å, the divacancy signature persists reliably, and shifting into strong underfocus (−850 Å and −950 Å) consistently reproduces the diagnostic enhancement of the two horizontal lateral bright spots.

Finally, in *in situ* irradiation experiments, the transition from the initial divacancy contrast (acquired at a working underfocus of $\Delta f \approx -610$ Å at 40 s) to the $R_{str}$ rhombus motif ($\Delta f \approx -850$ Å at 120 s) occurs naturally without manual adjustment of the objective lens focus. Specifically, within thin-plate elasticity theory, the vertical buckling deflection $w_{max}$ of a TEM foil of thickness $h \approx 10$ nm over an irradiated beam radius $R \approx 100$ nm scales as $w_{max} \approx R\,\sqrt{(1.5\,\Delta\varepsilon)}$. Thus, an in-plane radiation-induced strain mismatch as small as $\Delta\varepsilon \approx 4 \times 10^{-4}$ (0.04%) suffices to induce a local vertical deflection of $w_{max} \approx 24$ nm (240 Å)—naturally shifting the local objective defocus from −610 Å to −850 Å while preserving the validity of local GPA strain mapping across continuous {111} lattice fringes.

## Section S2. Wide-Field HRTEM Overview of Defect Evolution near the $Ge_{0.15}Si_{0.85}$/Si(001) Heterointerface

To confirm that the structural transformations analyzed in Section 3.2 of the main text occur within a single, continuous defect ensemble governed by interfacial strain, wide-field *in situ* HRTEM micrographs encompassing the pseudomorphic $Ge_{0.15}Si_{0.85}$/Si(001) heterointerface were recorded during 1250 keV electron irradiation at 200 °C (Fig. S2). These overview images verify that defect nucleation is strictly localized within the tensile-strained Si layer at a distance of approximately 8 nm from the heterointerface—where the local elastic strain barrier suppresses mutual point-defect recombination and enables the direct, real-time tracking of the exact same defect across sequential irradiation stages.

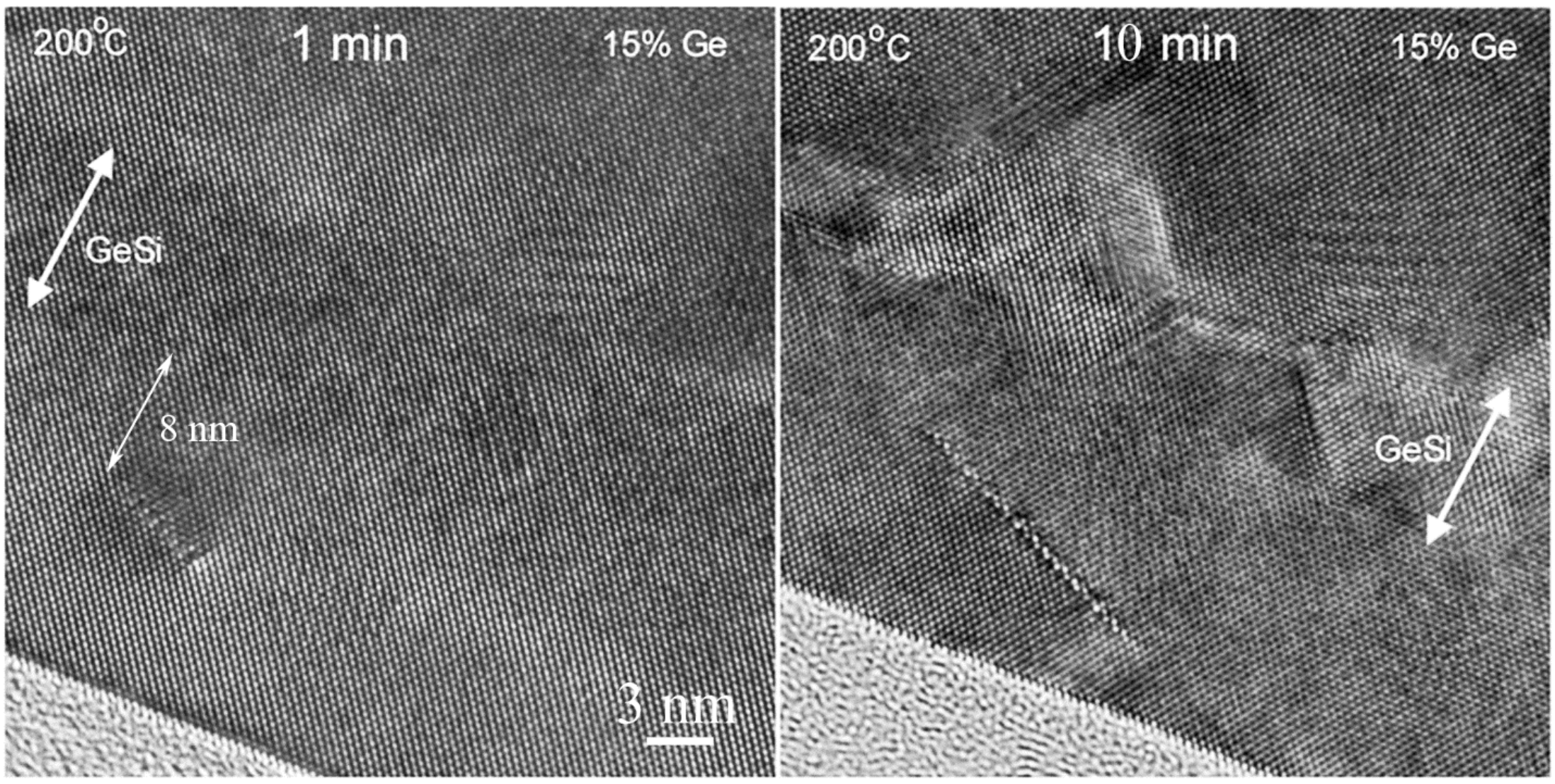

**Figure S2.** Wide-field *in situ* HRTEM micrographs of the pseudomorphic $Ge_{0.15}Si_{0.85}/Si(001)$ heterostructure under 1250 keV electron irradiation at 200 °C, capturing both the heterointerface and the exact same {113} defect located ~8 nm away from the boundary within the tensile-strained Si layer. **(a)** Early irradiation stage (60 s) showing primary V–I clustering (close Frenkel-pair aggregation). **(b)** Subsequent stage (600 s) demonstrating the direct evolution of the same defect into a well-defined, stabilized $V_2$–Is configuration—in complete agreement with the enlarged kinetic sequence presented in Fig. 2 of the main text.

## Section S3. Aberration-Corrected STEM Visualization of Early Point-Defect Clustering at the Open Surface of a Thin Si Foil

To complement the phase-contrast HRTEM observations presented in the main text, this section provides a direct real-space view of the nascent, pre-ordered stage of radiation-induced point-defect clustering in an ultra-thin Si(110) foil with a free surface. While conventional HRTEM primarily captures the defect ensemble after self-organization along {113} habit planes, aberration-corrected high-angle annular dark-field scanning transmission electron microscopy (HAADF-STEM) resolves individual, uncoordinated atomic displacements at the very onset of clustering (Fig. S3).

In the undistorted Si(110) matrix, atomic columns appear as bright dumbbells oriented along ⟨001⟩ with an intercolumn spacing of 0.136 nm. Within the irradiated zone where {113} defect nucleation initiates, HAADF-STEM reveals a disordered transitional state comprising two primary elementary features:

- **⟨110⟩-split self-interstitials:** Individual ⟨110⟩-split interstitials viewed end-on manifest as characteristic linear triplets aligned along the ⟨001⟩ dumbbell axis (indicated by arrows and thin white rectangles in Fig. S3). Each triplet consists of the two bright host matrix columns (0.136 nm apart) accompanied by a weaker third intensity maximum displaced along the same ⟨001⟩ axis by ~0.12 nm—in close agreement with VASP DFT calculations, which yield projected displacements of 0.10 nm and 0.05 nm for the two atoms of the split dumbbell due to its slight tilt relative to the viewing axis. This collinear geometry directly accounts for the apparent elongation of atomic columns observed in conventional HRTEM images (Section 3.2 of the main text).

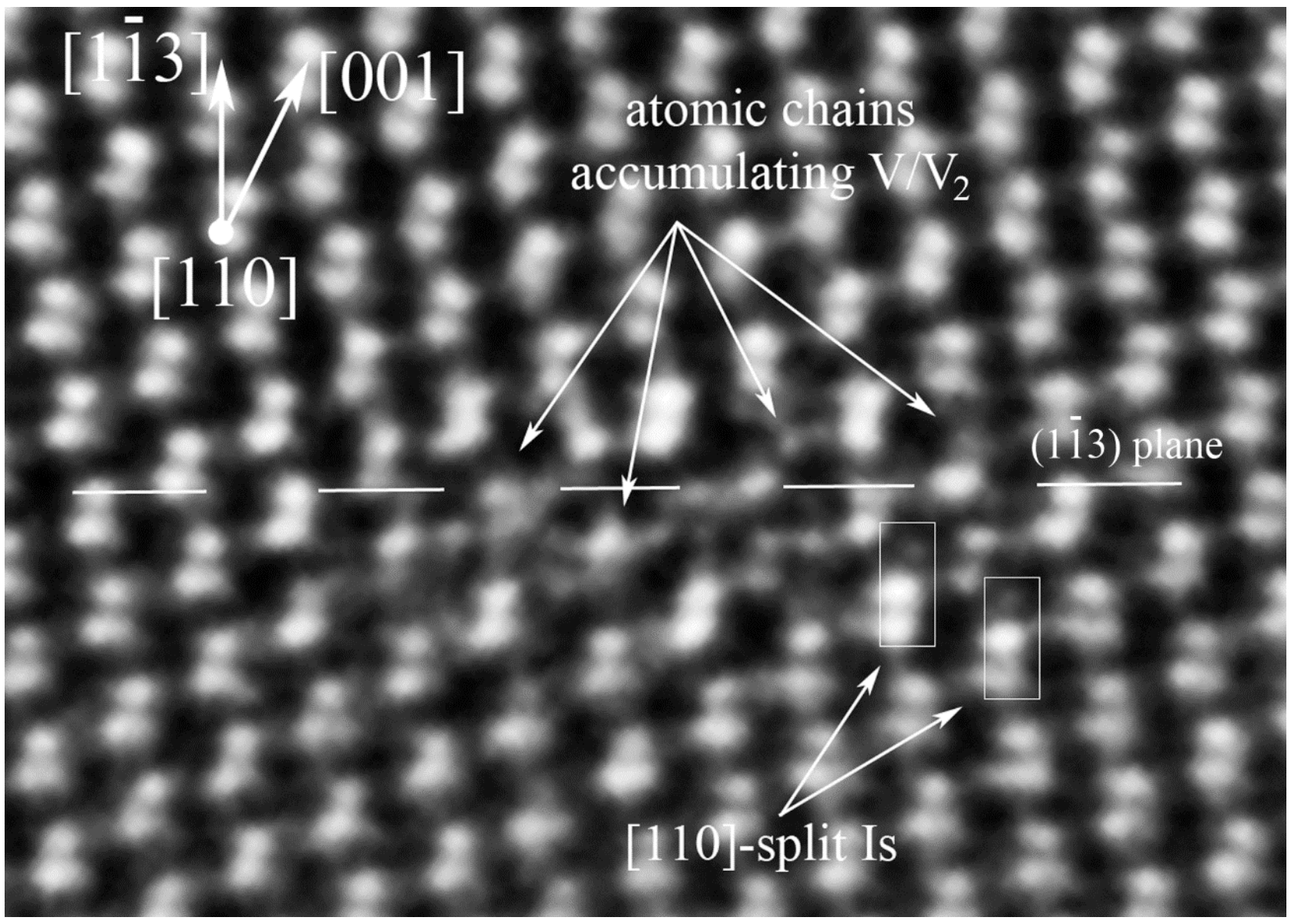

**Figure S3.** Aberration-corrected high-resolution HAADF-STEM image capturing the pristine "chaos" of individual point defects and their primary aggregates at the ultra-thin edge of a Si(110) foil under initial electron exposure in a Titan 80-300 microscope at 300 keV. Thin white rectangles enclose ⟨110⟩-split self-interstitials appearing as linear triplets aligned along the ⟨001⟩ direction (two bright matrix dumbbell columns separated by 0.136 nm plus a weaker third spot continuing the ⟨001⟩ axis, directly demonstrating the ⟨001⟩ column elongation). Arrows label transient interstitial configurations coexisting with intensity-depleted matrix dumbbells localized along the $(1\bar{1}3)$ plane due to vacancy clustering. *Micrograph courtesy of Dr. A. Chuvilin.*

- **Vacancy-depleted matrix dumbbells:** Along the incipient {113} trace, vacancy accumulation is evidenced by defective matrix dumbbells exhibiting reduced or asymmetric contrast intensity in one or both atomic columns. While these intensity variations confirm the spatial co-clustering of vacancies and self-interstitials from the earliest stage, the exact number of vacancies within individual depleted columns cannot be uniquely quantified from HAADF-STEM intensity alone.

### Physical Interpretation: Decoding the Early-Stage Defect "Chaos"

At first glance, the aberration-corrected HAADF-STEM image (Fig. S3) appears as a seemingly disordered, chaotic distribution of damaged dumbbells—a typical challenge when attempting to interpret early-stage radiation damage solely via incoherent Z-contrast imaging. Unlike phase-contrast HRTEM—where the contrast transfer function selectively highlights the cooperative envelope of the second coordination sphere ($R_{str}$ motif)—direct STEM imaging resolves individual, uncoordinated atomic displacements at sub-angstrom resolution, making structural identification impossible without an established atomistic template.

However, interpreted within the framework developed in the main text, this micrograph serves as a direct real-space snapshot of the elementary building blocks of early $(1\bar{1}3)$ defect nucleation:

1. **Primary Vacancy/Divacancy–Interstitial Pinning:** Rather than forming continuous, planar interstitial chains (as assumed in classical equilibrium models for interstitial supersaturation), the initial damage consists of discrete, short-range correlated complexes—specifically, single-vacancy and divacancy columns (dumbbells) locally pinned by adjacent $\langle 110 \rangle$-split self-interstitials (Is) situated at second-neighbor positions.

2. **Absence of Long-Range Ordering:** Because the focused STEM electron probe induces intense local excitation and rapid surface sinks on the open foil, the defect ensemble is frozen at its nascent stage—capturing individual vacancy–interstitial precursors before they can coalesce into extended, continuous H-$Si_{113}$ ribbons.

The observed structural disorder represents the pre-ordered, multi-layered distribution of intrinsic defects trapped within the second coordination sphere of the diamond lattice. While the deterministic real-space tracking of individual Watkins divacancies within this dense stochastic pattern is limited by projection-induced sub-layer overlaps, the experimental contrast directly validates the spatial layout of split configurations and vacancy-trapping regions observed by conventional HRTEM in our work. Such highly complex, non-planar atomistic configurations define the empirical boundary conditions for advanced statistical data reduction and atomistic machine-learning (ML) analysis of radiation-induced phase transitions in group-IV semiconductors [1].

## Section S4. First-Principles Formation Energies of Primary Point Defects and Complexes (VASP Benchmarks)

To establish the thermodynamic driving forces governing the early stages of point-defect aggregation, spin-polarized density functional theory (DFT) calculations (within both GGA and LDA approximations) of neutral monovacancies ($V_0$), divacancies ($V_2$), $\langle 110 \rangle$-split self-interstitials (I), and correlated interstitial–vacancy complexes (I–V and $V_2$–I) in crystalline Si were performed using the VASP code with PAW and ultrasoft Vanderbilt pseudopotentials. A 64-atom supercell ($a = 5.46$ Å), a $2 \times 2 \times 2$ Monkhorst–Pack $k$-point mesh, and a 250 eV plane-wave cutoff energy were employed, with structural relaxations converged to residual forces below 0.01 eV/Å and an electronic energy tolerance of $10^{-4}$ eV.

**Table S1.** Calculated total formation energies (*E*_f) and normalized formation energies per elementary point defect (*E*_f / *N*_defects) for intrinsic point defects and primary complexes in crystalline Si (64-atom supercell, VASP GGA/LDA), compared with benchmark literature values. Dashes (—) indicate configurations not evaluated in the respective datasets.

| Defect Configuration | Total Formation Energy, This Work (eV) | Total Formation Energy, Literature Benchmarks (eV) | Formation Energy per Elementary Defect (eV / defect) |
| --- | --- | --- | --- |
| **$\langle 110 \rangle$-split self-interstitial (I)** | 3.30–3.60 | 3.30–3.70 [7–9] | — *(single defect)* |
| **Di-interstitial ($I_2$)** | — | 4.91–6.69 [10,11] | 2.45–3.36 |
| **Monovacancy ($V_0$)** | 3.51–3.60 | 3.55–3.63 [2,8,9] | — *(single defect)* |
| **Divacancy ($V_2$)** | 5.10–5.30 | 4.94–5.80 [3–6] | 2.42–2.90 |
| **Frenkel pair (I–V)** | 4.37 | 4.26–4.32 [8,9] | 2.13–2.18 |
| **Pinned divacancy ($V_2$–I)** | 4.96 | — | 1.63 |

### Thermodynamic Interpretation

As summarized in Table S1, the calculated formation energies for isolated point defects ($\langle 110 \rangle$-split I, $V_0$, and $V_2$) show close agreement with established *ab initio* benchmarks. Crucially, evaluating the energetics of correlated complexes reveals a pronounced thermodynamic stabilization upon point-defect pairing:

1. **Substantial Energy Gain per Defect:** While an isolated monovacancy or split self-interstitial requires ~3.3–3.6 eV, the formation energy per elementary defect drops to 2.13–2.18 eV in a correlated I–V pair and reaches a minimum of **1.63 eV per defect** in the three-particle **$V_2$–I** complex.
2. **Stabilization of $V_2$ by Self-Interstitial Trapping:** Remarkably, the total formation energy of the **$V_2$–I** complex (4.96 eV) is lower than that of an isolated divacancy $V_2$ (5.10–5.30 eV), reflecting an effective energy reduction of ~0.5–0.7 eV relative to the separate defect constituents (depending on the exchange-correlation functional). This confirms that the local elastic strain compensation between the $V_2$ core and the adjacent $\langle 110 \rangle$-split self-interstitial creates a deep thermodynamic well that suppresses mutual annihilation and promotes subsequent clustering.

## Section S5. Structural and Thermodynamic Comparison with the Benchmark Takeda {113} Model

To benchmark the energetic and topological properties of the newly identified $H\text{-}Si_{113}$ phase against the classical interstitial-type {113} defect established by Takeda [12], comparative first-principles structural models and formation energy profiles (computed within both GGA and LDA approximations using the SIESTA code) are compiled in Figs. S4 and S5. In addition, the complete three-dimensional atomic coordinates of the initial $V_2$–$I_2$ template, the DFT-relaxed 304-atom $H\text{-}Si_{113}$ phase, and the reference Takeda structure are provided as ancillary data files compatible with the **VESTA** visualization software.

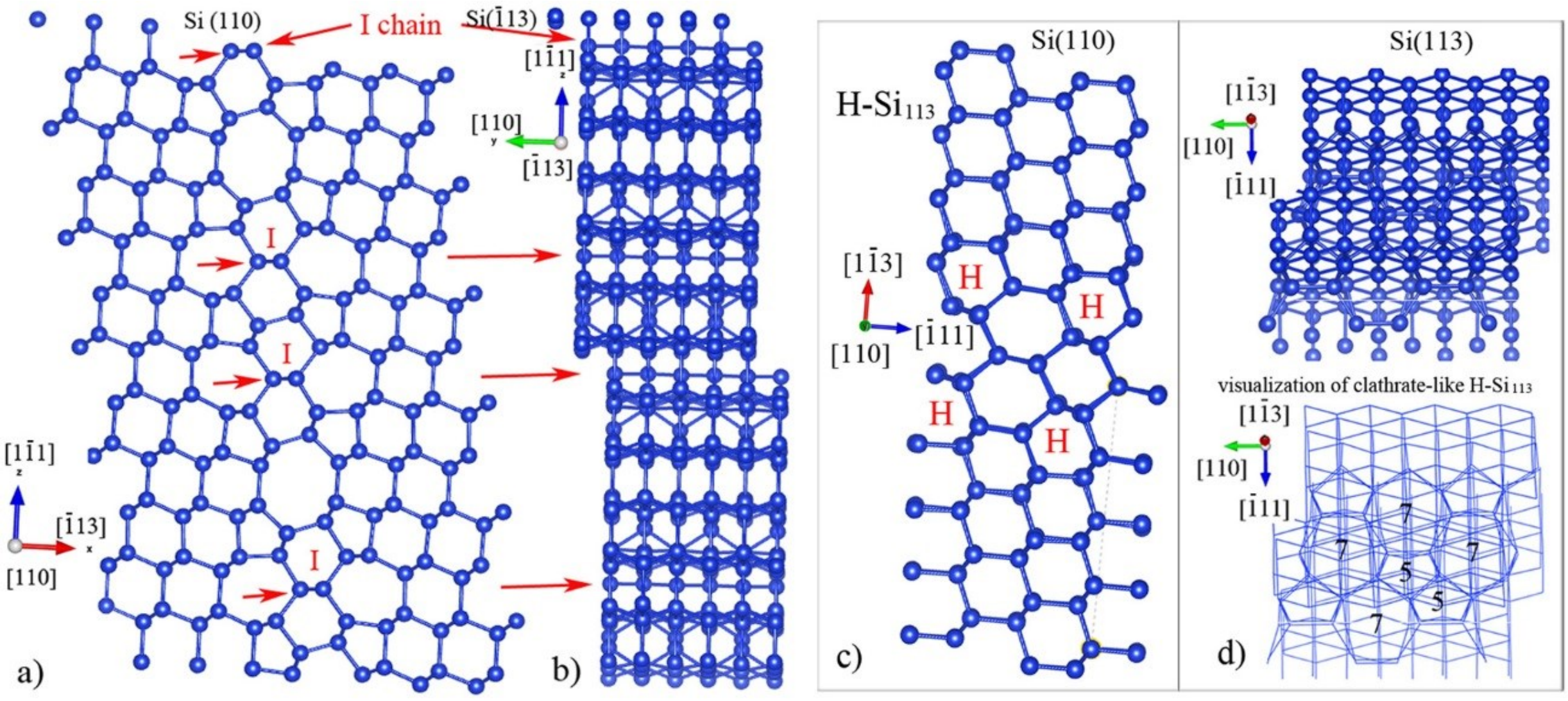

**Figure S4.** Comparison of the benchmark Takeda {113} defect structure **(a, b)** with the multi-layered $H\text{-}Si_{113}$ clathrate phase **(c, d)**. **(a, b)** The classical Takeda **IIO** configuration—consisting of double $\langle 110 \rangle$ self-interstitial chains (**II**) separated by eight-membered rings (**O**)—viewed along the (110) cross-section **(a)** and projected onto the ($\bar{1}13$) habit plane **(b)**. **(c, d)** Corresponding

(110) **(c)** and $(1\bar{1}3)$ **(d)** projections of the stacked, multi-layered $H\text{-}Si_{113}$ structure, highlighting the higher density of reconstructed bonds across adjacent $(1\bar{1}1)$ sub-layers.

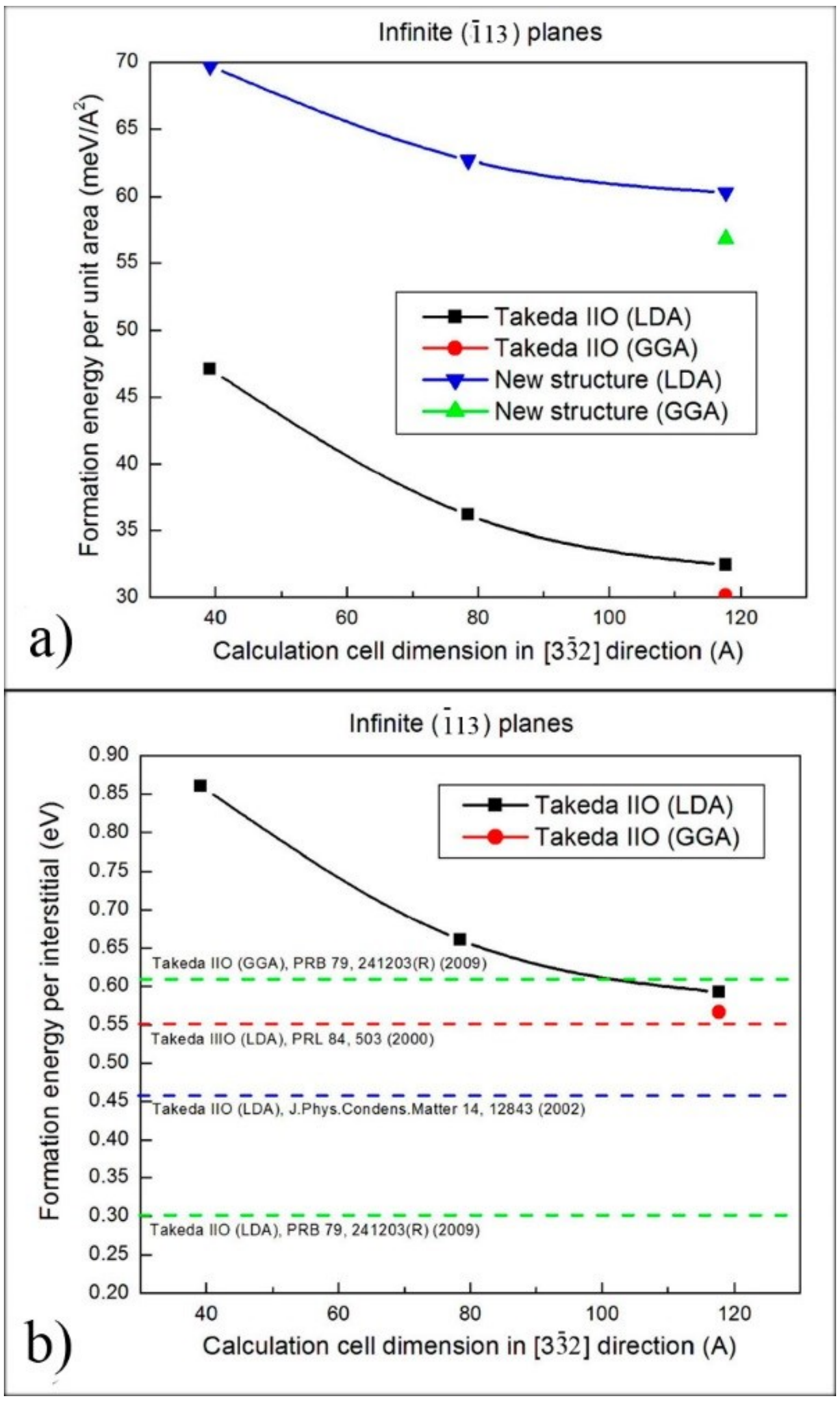

**Figure S5.** Thermodynamic comparison of defect formation energies (in $meV/Å^2$) calculated via DFT (GGA and LDA): **(a)** Formation energy of the multi-layered $H\text{-}Si_{113}$ structure versus the benchmark Takeda **IIO** configuration as a function of the supercell dimension along the $[3\bar{3}2]$ direction (up to 120 Å). **(b)** Historical compilation of calculated formation energies reported across different years and computational studies for the benchmark Takeda **IIO** structural unit (where **I** denotes a ⟨110⟩ interstitial chain and **O** denotes an eight-membered ring), confirming the consistency of our reference baseline (~30 $meV/Å^2$ in GGA).

## Thermodynamic vs. Kinetic Stabilization

As shown in Fig. S5(a), across all evaluated supercell sizes along ⟨332⟩ (reaching 120 Å), the multi-layered $H\text{-}Si_{113}$ phase exhibits a higher formation energy (~55 $meV/Å^2$ in GGA) compared to the single-layer Takeda **IIO** configuration (~30 $meV/Å^2$ in GGA, consistent with the multi-year theoretical benchmarks summarized in Fig. S5(b)). This energetic difference directly reflects the structural architecture visible in Fig. S4: whereas the Takeda **IIO** model minimizes interfacial strain by confining isolated interstitial chains (**I**) and eight-membered rings (**O**) to a single atomic habit plane, the $H\text{-}Si_{113}$ phase accommodates overlapping, stacked defect layers derived from pre-existing $V_2$–2I templates. Consequently, under non-equilibrium electron irradiation or ion implantation, the formation of $H\text{-}Si_{113}$ is governed by **kinetic trapping and local elastic strain-** **compensation barriers** within the second coordination sphere, rather than by reaching the global thermodynamic ground state.

**References**

1. A. Hamedani , J. Byggmästar , F. Djurabekova , G. Alahyarizadeh , R. Ghaderi , A. Minuchehr & K. Nordlund, Insights into the primary radiation damage of silicon by a machine learning interatomic potential, Materials Research Letters, 8:10, 364 (2020)
2. F. Corsetti, and A.A. Mostofi, System-size convergence of point defect properties: The case of the silicon vacancy Phys. Rev. B **84,** 035209 (2011).
3. R. R. Wixom and A. F. Wright, Formation energies, binding energies, structure, and electronic transitions of Si divacancies studied by density functional calculations Phys. Rev. B **74,** 205208 **(**2006).
4. Jun-ichi Iwata, Kenji Shiraishi, and Atsushi Oshiyama, Large-scale density-functional calculations on silicon divacanciesPhys. Rev. B **77,** 115208 **(**2008).
5. T.E.M. Staab, A. Sieck, M. Haugk, M.J. Puska, Th. Frauenheim, and H.S. Leipner, Stability of large vacancy clusters in siliconPhys. Rev. B **65**, 115210 (2002)
6. M. Pesola, J. von Boehm, S. Pöykkö, and R. M. Nieminen, Spin-density study of the silicon divacancyPhys. Rev. B **58,** 1106 (1998).
7. M. Tang, L. Colombo, Jing Zhu and T. Diaz de la Rubia, Intrinsic point defects in crystalline silicon: Tight-binding molecular dynamics studies of self-diffusion, interstitial-vacancy recombination, and formation volumes, Phys. Rev. B **68,** 14279, (1997.,
8. S. Goedecker, T. Deutsch, and L. Billard, A Fourfold Coordinated Point Defect in Silicon, Phys. Rev. Lett., **88**, 235501 (2002).
9. O. K. Al-Mushadani and R. J. Needs, Free-energy calculations of intrinsic point defects in silicon Phys. Rev. B, **68**, 235205 (2003).
10. Jeongnim Kim, Florian Kirchhoff, Wilfried G. Aulbur, John W. Wilkins, Furrukh S. Khan, and Georg Kresse, Thermally Activated Reorientation of Di-interstitial Defects in Silicon, Phys. Rev. Lett. **83,** (1999), 1990.
11. A. Bongiorno, L. Colombo, F. Cargnoni, C. Gatti and M. Rosati, Evolution of energetics and bonding of compact self-interstitial clusters in Si, Europhys. Lett. **50**, 608 (2000).
12. S. Takeda, M. Kohyama, and K. Ibe, Interstitial defects on {113} in Si and Ge: Line defect configuration incorporated with a self-interstitial atom chain, Philos. Mag. A **70**, 287 (1994).